\documentclass[11pt, reqno]{amsart}
\usepackage[T1]{fontenc}
\usepackage[utf8]{inputenc}
\usepackage[margin=0.85in]{geometry}
\usepackage{mathtools,amssymb,amsmath,amsthm}
\numberwithin{equation}{section}
\usepackage{mathrsfs}
\usepackage{enumitem}
\usepackage{booktabs}
\usepackage{array}
\usepackage{placeins}
\usepackage{graphicx}
\usepackage{doi}
\usepackage[]{cite}
\usepackage{hyperref}
\hypersetup{
    colorlinks=true,
    linkcolor=blue,
    citecolor=red,
    urlcolor=blue,
}

\AtBeginDocument{%
    \let\originalref\ref
    \renewcommand{\eqref}[1]{(\originalref{#1})}%
}

\usepackage{lineno}

\usepackage{amscd}

\usepackage{xfrac}
\usepackage{tikz}
\usepackage{algorithmic}
\usepackage{asymptote}
\usepackage{url}
\usepackage{bbm}
\usepackage{kantlipsum}
\usepackage{tcolorbox}
\tcbuselibrary{skins}

\theoremstyle{plain}
\newtheorem{theorem}{Theorem}[section]
\newtheorem{corollary}[theorem]{Corollary}
\newtheorem{lemma}[theorem]{Lemma}
\newtheorem{proposition}[theorem]{Proposition}

\newcommand\restr[2]{{
  \left.\kern-\nulldelimiterspace 
  #1 
  \vphantom{\big|} 
  \right|_{#2} 
  }}

\newcommand{\im}{\text{Im}}

\newcommand{\coker}{\text{coker}}

\newcommand{\A}{\mathcal{A}}
\newcommand{\B}{\mathcal{B}}

\newcommand{\R}{\mathbb{R}}
\newcommand{\Q}{\mathbb{Q}}
\newcommand{\Z}{\mathbb{Z}}
\newcommand{\F}{\mathbb{F}}
\newcommand{\T}{\mathbb{T}}
\newcommand{\FF}{\mathcal{F}}

\newcommand{\EE}{\mathcal{E}}

\def\beqr{\begin{eqnarray}}
\def\eqnr{\end{eqnarray}}
\def\beq{\begin{equation}}
\def\beqn{\begin{equation*}}
\def\bc{\begin{center}}
\def\ec{\end{center}}
\def\eqn{\end{equation}}
\def\eqnn{\end{equation*}}
\def\bef{\begin{figure}}
\def\enf{\end{figure}}

\def\etl{$et~al.$~}
\def\la{\langle}
\def\ra{\rangle}
\def\l{\left}
\def\r{\right}

\begin{document}

\title{Limits of the Directed Abelian Sandpile on a Cylinder}
\author{Abdul Quadir}
\email{abdulq2013@gmail.com}
\address{Mathematics with Computer Science, Guangdong Technion-Israel Institute of Technology, 241 Daxue Road, Shantou, Guangdong Province, 515 063, P. R. China.}
\address{Technion-Israel Institute of Technology, Haifa 32000, Israel.}

\begin{abstract}
    We investigate the algebraic limits of directed Abelian sandpile groups on cylindrical lattices with longitudinal depth $n$ and transverse circumference $L$. Using a polynomial-module representation, we construct compatible longitudinal projections and embeddings together with transverse repetition and folding homomorphisms. The transverse direct limits admit a dynamical interpretation as periodic points of toral automorphisms, while the longitudinal inverse limits have explicit $p$-adic decompositions. We characterize the images of both mixed-limit comparison homomorphisms intrinsically as periodic and polynomial-power-torsion subgroups, and establish their injectivity, density, and failure of surjectivity. The two comparisons are related by a natural bilinear pairing, while explicit arithmetic formulas quantify the growth of the minimum transverse period required to represent compatible torsion elements.
    We further determine the abstract structures of both mixed-limit cokernels, which are isomorphic divisible Abelian groups.
    For cyclic coverings of general transverse graphs, we determine the prime-primary ranks of the fixed-depth limits from the reductions of the twisted determinant modulo each prime. The sunlet family provides an explicit example in which the $2$-primary component vanishes.
\end{abstract}

\subjclass[2020]{Primary 05C25; Secondary 05C50, 20E18, 20K25, 18A30}
\keywords{Abelian sandpile groups; directed cylindrical graphs; direct and inverse limits; profinite completion; $p$-adic groups; polynomial modules; cyclic graph coverings; toral automorphisms}
\maketitle


\section{Introduction}~\label{Sec-Intro}
The Abelian sandpile model, introduced by Bak, Tang, and Wiesenfeld \cite{Bak_1987} as a paradigmatic example of self-organized criticality, has become an important mathematical object that connects statistical mechanics, graph theory, algebraic combinatorics, probability, and discrete dynamical systems. One of its central mathematical features is the finite Abelian group structure of recurrent configurations. The algebraic formulation developed by Dhar \cite{Dhar_1989, Dhar_1990, Dhar_1999} identifies this group with the cokernel of a reduced graph Laplacian, whose Smith normal form determines its decomposition into cyclic groups. Further algebraic investigations include the work of Dhar~\etl on toppling invariants \cite{Dhar_1995} and Biggs on critical groups and graph chip-firing \cite{Biggs_1999}. Beyond these algebraic properties, sandpile models exhibit rich geometric and harmonic structures, as illustrated by Kalinin and Shkolnikov's work on tropical curves and sandpile solitons \cite{Kalinin_2016, Kalinin_2020}, the harmonic dynamics studied by Lang and Shkolnikov \cite{Lang_2019}, and the harmonic-model approach of Schmidt and Verbitskiy \cite{Schmidt_2009}. More recently, Lang and Shkolnikov \cite{Lang_2022} and Shkolnikov \cite{Shkolnikov_2025} have investigated natural homomorphisms and algebraic limiting constructions for sandpile groups.

An important question concerns the behavior of sandpile groups under changes in the size or geometry of the underlying graph. Although enlarging a finite graph produces another sandpile group, such an enlargement does not necessarily induce a canonical injection or projection between the corresponding groups. These homomorphisms must be constructed explicitly, and their compatibility with the toppling operators must be established. Directed sandpiles with multiple downward neighbors have been studied by Dhar and collaborators \cite{Dhar_2016}, while Abelian sandpiles on cylindrical geometries have also been investigated by Eckmann~\etl~\cite{Eckmann_2023}. In contrast to these dynamical investigations and the planar constructions considered in \cite{Lang_2022, Shkolnikov_2025}, the present work focuses on the algebraic limiting structures of a directed cylindrical sandpile with two independent geometric parameters.

We consider the directed Abelian sandpile on a cylindrical lattice of longitudinal depth $n$ and transverse circumference $L$. The transverse direction is periodic, while grains are dissipated through a sink in the final longitudinal layer. The recurrent sandpile group admits the finite-dimensional presentation
\beq
S(n,L)\cong \dfrac{\Z^L}{B_L^n\Z^L},~\qquad\qquad~B_L=3I-T_L-T_L^{-1},
\eqn
where $T_L$ denotes the cyclic shift operator on $L$ coordinates. This reduction, together with the finite-group structure and its connection with recurrent dynamics, was established in our earlier work \cite{Quadir_arXiv2026}. The present paper develops the associated homomorphisms, their algebraic limits, and the obstructions that arise when the longitudinal and transverse limiting procedures are interchanged.

The two geometric parameters give rise to four natural families of homomorphisms. For fixed circumference $L$, longitudinal projections define an inverse system, while multiplication by suitable powers of $B_L$ defines a direct system. In the transverse direction, repetition of periodic vectors induces injective homomorphisms, whereas folding by summation over residue classes gives surjective homomorphisms. These maps satisfy compatibility relations at every finite stage, providing a two-parameter system of finite Abelian groups. Our analysis is based on the polynomial representation
\beq
S(n,L)\cong \dfrac{\mathbb Z[x]}{(q(x)^n,x^L-1)},~\qquad\qquad~q(x)=x^2-3x+1.
\eqn
The longitudinal depth and transverse circumference therefore enter through two distinct algebraic relations, $q(x)^n=0$ and $x^L=1$. This formulation allows the resulting limiting groups to be investigated using finite-rank polynomial modules, rational quotients, and profinite completions. The polynomial representation also provides a connection with algebraic dynamics. Writing
\beq
M_n=\Z[x]/(q(x)^n),
\eqn
multiplication by $x$ induces a toral automorphism $\tau_n$ on
\beq
\T_n =M_n\otimes_{\Z}(\R/\Z) \cong(\R/\Z)^{2n}.
\eqn
The finite sandpile groups can then be identified with the periodic-point groups $S(n, L) \cong \operatorname{Fix}(\tau_n^L)$. For $n=1$, the corresponding automorphism is integrally conjugate to the classical hyperbolic cat map~\cite{Dyson_1992}, connecting the transverse construction with algebraic dynamics~\cite{Schmidt_1995}. For every fixed $n$, we establish
\beq
\varinjlim_L S(n,L)\cong(\mathbb Q/\mathbb Z)^{2n},~\qquad~\varprojlim_L S(n,L)\cong\widehat{\mathbb Z}^{2n}.
\eqn

For fixed $L$, the longitudinal inverse limit admits an explicit decomposition into free $p$-adic modules, with ranks determined by the generalized zero-eigenspaces of $B_L$ modulo $p$. We further obtain an exact formula for the finite-level $p$-ranks,
\beq
r_p(n,L) = \deg\gcd_{\mathbb F_p[x]}\big(q(x)^n,x^L-1\big),
\eqn
which connects the arithmetic structure of finite sandpile groups with their longitudinal completions and the minimum-period obstructions developed below.

Our principal results concern the interchange of longitudinal and transverse limiting procedures. We consider the canonical comparison homomorphisms
\beq
\Theta:\varinjlim_L\varprojlim_n S(n,L) \longrightarrow \varprojlim_n\varinjlim_L S(n,L),~\qquad
\Omega:\varinjlim_n\varprojlim_L S(n,L) \longrightarrow \varprojlim_L\varinjlim_n S(n,L).
\eqn

Although the finite-stage homomorphisms are compatible, the corresponding mixed limiting procedures need not commute. We prove that both comparison maps are injective but not surjective, and that their images are dense in the respective targets equipped with the natural inverse-limit topologies.
More precisely, writing
\beq
\B=\varprojlim_n\varinjlim_L S(n,L),
\qquad
\B'=\varprojlim_L\varinjlim_n S(n,L),
\eqn
we obtain the intrinsic characterizations
\beq
\operatorname{Im}\Theta = \bigcup_{L\geq1}B[x^L-1],~\qquad~\operatorname{Im}\Omega = \bigcup_{N\geq1}B'[q(x)^N],
\eqn
where $\B[f]$ denotes the kernel of multiplication by $f$ on $B$, and similarly for $B'$. Thus, the first image consists of elements possessing a uniform finite transverse period, while the second consists of elements annihilated by a uniformly bounded power of $q(x)$. The failure of surjectivity has a structural explanation: both sources are torsion-free, whereas their targets contain nonzero torsion elements.

Beyond this general obstruction, we obtain explicit arithmetic descriptions of the required periods of representation. For the first comparison, we construct compatible elements of prime order whose minimum representing circumference grows with longitudinal depth. In particular, for an element of order two,
\beq
L_{\min}(n) = 3\cdot2^{\lceil\log_2 n\rceil}.
\eqn

This construction extends to arbitrary prime orders, with minimum-width formulas determined by the multiplicative orders of $x$ in finite polynomial quotient rings. For the opposite comparison, we construct explicit torsion elements whose minimum representing longitudinal depths grow without bound as the circumference increases. These results provide quantitative arithmetic obstructions to the commutation of the two mixed limits.

We also establish natural perfect pairings on the finite sandpile groups, under which longitudinal projections are adjoint to embeddings and transverse repetition is adjoint to folding. These finite-stage adjointness relations induce a common bilinear pairing between the sources of the two mixed comparison maps. Furthermore, we determine the algebraic structures of their cokernels, obtaining an isomorphism of abstract Abelian groups

\beq
\operatorname{coker}\Theta \cong \operatorname{coker}\Omega \cong \Q^{(\mathfrak{c})} \oplus \bigoplus_p (\Q_p/\Z_p)^{(\mathfrak{c})},
\eqn

where $\mathfrak{c}=2^{\aleph_0}$ and the superscript denotes a direct sum of $\mathfrak{c}$ copies. In particular, the two cokernels have identical abstract group structures, although the comparison maps arise from different limiting procedures. Since both comparison images are dense, their quotient topologies are indiscrete.

Finally, we extend the fixed-depth transverse limit constructions to directed cylinders over more general transverse graphs and their cyclic coverings. Using voltage-weighted Laplacians, we obtain polynomial-module presentations for these graph families. Under a primitivity condition on the twisted determinant, the transverse limits are determined by the corresponding rational quotient and profinite completion. We further show that their prime-primary ranks depend on the reductions of the twisted determinant modulo each prime. An explicit sunlet family illustrates this arithmetic dependence: unlike the original cycle, its transverse limits have no nontrivial $2$-primary component. Related investigations of graph Jacobians in voltage-covering towers using Iwasawa-theoretic methods provide additional context for these constructions~\cite{Gonet_2022}.

The paper is organized as follows. Section~\ref{Sec-Model} introduces the directed cylinder and develops its polynomial representation. Section~\ref{Sec-Nat_Homo_Compat} constructs the natural homomorphisms and establishes their compatibility. Section~\ref{Sec-Arith_Struc_Long_Compl} studies the arithmetic structure of the transverse operator and the longitudinal completion. Section~\ref{Sec-Trans_Dir_Inv_Lim} determines the fixed-depth transverse limits and their interpretation through toral automorphisms. Sections~\ref{Sec-First_Mix_Lim} and~\ref{Sec-Remain_Lim_Regime} establish the mixed-limit comparison theorems, characterize their images, and investigate the corresponding arithmetic obstructions. Section~\ref{Sec-Dual_Gen_Poly} develops the perfect pairings, the adjoint relationship between the comparison maps, and the structure of their cokernels. Section~\ref{Sec-CyclicGraphCovers} extends the fixed-depth transverse limit constructions to cyclic graph coverings and analyzes the sunlet example. Section~\ref{Sec-Concl} concludes with further mathematical questions and possible extensions.

\section{The Directed Abelian Sandpile on A Cylinder and Polynomial Modules}~\label{Sec-Model}

\subsection{Definition of the directed cylinder}~\label{SubSec-Sec2-Def}
Let $n, L \geq 1$. We define the finite directed cylindrical graph $G_{n,L}$ with vertex set $V_{n,L} = \{ (j,y): 1\leq j \leq n, y\in \Z/L\Z \}$. The coordinate $j$ denotes the longitudinal layer, while $y$ denotes the transverse position. The transverse coordinate is periodic $(j, y+L) = (j,y)$. For $1 \leq j <n$, every vertex $(j,y)$ has directed outgoing edges to $(j+1, y),~\quad~(j,y+1),~\quad~(j, y-1)$.
At the last longitudinal layer $j=n$, the outgoing longitudinal edge terminates at the sink. Thus every non-sink vertex has out-degree three. We adopt the cyclic multigraph convention: when $L=1$ or $L=2$, coinciding transverse edges are counted with their multiplicities. For $L = 1$, the multigraph convention gives $B_1 = (1)$, so $S(n, 1)$ is trivial for every $n\geq 1$. This ensures that the same algebraic operator applies for all positive circumferences.
A configuration is an assignment of a nonnegative integer height $h(j,y) \in \Z_{\geq 0}$ to each non-sink vertex. A vertex is unstable if $h(j,y) \geq 3$. When an unstable vertex topples, it loses three grains and sends one grain along each outgoing edge.
A stable configuration therefore satisfies  $h(j,y) \in \{0,1,2\}$. The existence of a dissipative sink ensures that every finite grain addition can be stabilized~\cite{Dhar_1989, Dhar_1990}.
Although the dynamics is directed along the longitudinal direction, the transverse edges connect neighboring sites within the same layer. Consequently, the transverse operator is symmetric, distinguishing the present construction from the original Dhar-Ramaswamy directed sandpile model~\cite{Dhar_1989}.
As investigated by Quadir~\etl~\cite{Quadir_arXiv2026}, this structure permits an exact reduction of the sandpile group to a quotient determined by the transverse operator. Let $T_L$ denote the cyclic shift operator on $\Z^L$. For $v = (v_0,\dots,v_{L-1})^T$, define
\beq
(T_Lv)_y = v_{y-1}
\eqn
with subscripts interpreted modulo $L$. The transverse toppling matrix is
\beq
B_L = 3I - T_L - T^{-1}_L.
\eqn
Since $B_L$ is symmetric and circulant, its eigenvalues are $3-2\cos(2\pi k/L)$, $0\leq k<L$, and therefore $1\leq\lambda_k\leq5$. Thus $B_L$ is positive definite and nonsingular.
Using column convention for toppling relations, the reduced toppling matrix of $G_{n, L}$ has the block-bidiagonal form
\beq
\Delta_{n,L} =
    \begin{pmatrix}
        B_L&0&0&\cdots&0\\
        -I&B_L&0&\cdots&0\\
        0&-I&B_L&\cdots&0\\
        \vdots&\ddots&\ddots&\ddots&\vdots\\
        0&\cdots&0&-I&B_L
    \end{pmatrix}.~\label{Eq-Sec2-Delta-nL}
\eqn
Since $\Delta_{n, L}$ is block triangular, its determinant is $\det\Delta_{n,L} = (\det B_L)^n$. The sandpile group is
\beq
S(n,L) = \dfrac{\Z^{nL}}{\Delta_{n,L}\Z^{nL}}.
\eqn
The block-bidiagonal structure of $\Delta_{n, L}$ permits an exact reduction to an $L$-dimensional quotient. In the cokernel of $\Delta_{n, L}$, the toppling relation at layer $j < n$ identifies a vector $v$ in layer $j + 1$ with $B_Lv$ in layer $j$. Iterating these relations, every class is represented by an element of the first layer. More precisely, the homomorphism induced by
\beqn
\l( v_1,\cdots, v_n \r) \longmapsto \sum_{j=1}^n B^{j-1}_L v_j
\eqnn
is surjective onto $\Z^L/B^n_L\Z^L$, since
\beqn
\sum_{j=1}^n B^{j-1}_L \l( \Delta_{n, L} u \r)_j = B^n_L u_n.
\eqnn
Both groups have order $(\det B_L)^n$, so the induced homomorphism is an isomorphism. Thus, as established in Ref.~\cite{Quadir_arXiv2026},
\beq
S(n, L) \cong \Z^L/B^n_L\Z^L,~\qquad~ B_L = 3I - T_L - T^{-1}_L
\eqn
Consequently,
\beqn
\mid S(n, L) \mid = \l( \det B_L \r)^n.
\eqnn

\subsection{Polynomial representation}
The periodic transverse direction admits a natural polynomial representation through
\beq
R_L = \Z[x]/(x^L-1).
\eqn
through the correspondence
\beq
(v_0, v_1, \ldots, v_{L-1}) \longleftrightarrow v_0 + v_1x + \cdots + v_{L-1}x^{L-1}.
\eqn
Under this identification, the cyclic shift $T_L$ corresponds to multiplication by $x$. Because $x^L=1$ in the quotient, multiplication by $T_L^{-1}$ corresponds to multiplication by $x^{-1}$. Therefore, the operator $B_L$ corresponds to multiplication by
\beq
b(x) =  3 -x - x^{-1}.
\eqn
Introducing the quadratic polynomial $q(x) = x^2 - 3x + 1$, we obtain
\beq
b(x) = -x^{-1}q(x).
\eqn
Because $-x^{-1}$ is a unit in the ring $R_L$, multiplication by $b(x)^n$ and $q(x)^n$ generate the same ideal in $R_L$.

\begin{theorem}[Polynomial Presentation]~\label{Th-Sec2-PolyRep}
    For every $n, L \geq 1$,
    \beq
    \boxed{ S(n,L) \cong \dfrac{\Z[x]}{\left(q(x)^n, x^L-1\right)},~\qquad~\qquad~ q(x) = x^2 - 3x +1.}
    \eqn
    Equivalently, defining $M_n=\Z[x]/(q(x)^n)$, we have
    \beq
    S(n,L) \cong M_n/(x^L-1)M_n.
    \eqn
\end{theorem}
\begin{proof}
    By the finite-dimensional reduction established in Section~\ref{SubSec-Sec2-Def},
    \beq
    \begin{aligned}
        S(n, L) &\cong R_L/b(x)^nR_L \\
        &\cong R_L/q(x)^nR_L \\
        &\cong \dfrac{\Z[x]}{(q(x)^n, x^L-1)} \\
        &\cong M_n/(x^L-1)M_n.
    \end{aligned} \nonumber
    \eqn
    The second isomorphism follows from $b(x)=-x^{-1}q(x)$, while the remaining identifications follow from the quotient presentations.
\end{proof}
The polynomial presentation reveals a fundamental distinction between the two geometric parameters. The longitudinal depth and transverse circumference enter through the relations, respectively
\beqn
q(x)^n = 0,~\qquad\qquad~ x^L = 1.
\eqnn
Thus, increasing $n$ changes the order of nilpotent thickening of the quadratic relation, while increasing $L$ changes the periodicity constraint.

\subsection{Structure of the polynomial module}~\label{SubSec-Sec2-StrucPolyModule}
Since $q(x) = x^2 - 3x + 1$ is monic of degree two, every element of $M_n = \Z[x]/(q(x)^n)$ admits a unique representation of the form
\beq
f(x) = \sum_{j=0}^{n-1} (a_j + b_jx) q(x)^j~\quad~\mod q(x)^n,~\qquad~\qquad~\qquad~a_j,~b_j\in \Z
\eqn
Consequently, $M_n$ is a free Abelian group of rank $2n$, with integral basis
\beq
\EE_n = \{1, x, q, xq, \ldots, q^{n-1}, xq^{n-1}\}.
\eqn
In particular, $M_n \cong \Z^{2n}$. Moreover, $x$ is a unit in $M_n$. Indeed, the identity $ x(3-x) = 1-q(x)$ and $q(x)^n=0$ gives,
\beq
x^{-1}=(3-x)\sum_{j=0}^{n-1}q(x)^j.
\eqn
Thus $M_n$ is a free Abelian group of finite rank on which multiplication by $x$ acts as an automorphism. 

\section{Natural Homomorphisms and Compatibility}~\label{Sec-Nat_Homo_Compat}

The polynomial and matrix presentations allow four natural families of homomorphisms to be constructed. Two act longitudinally and two transversely. Throughout this section, we consider $m > n$ and $L \mid K$. These homomorphisms can be understood in terms of the two algebraic relations that define the finite sandpile groups. Let
\beqn
\Lambda = \Z[x, x^{-1}],~\qquad~\qquad~ M_n = \Lambda/(q(x)^n).
\eqnn
Since $x$ is invertible in $M_n$, this definition agrees with the polynomial module introduced in Section~\ref{SubSec-Sec2-StrucPolyModule}. The sandpile group admits the tensor-product representation
\beq
S(n,L)\cong M_n\otimes_\Lambda\frac{\Lambda}{(x^L-1)}.
\eqn
The longitudinal maps are induced by the natural quotient maps and multiplication by powers of $b(x)=-x^{-1}q(x)$, whereas the transverse maps arise from repetition and reduction associated with the relation $x^L=1$. This provides a common algebraic framework for their construction and compatibility.

\subsection{Longitudinal projections and embeddings}
Since $B^m_L \Z^L \subseteq B^n_L\Z^L$, there is a natural quotient homomorphism
\beq
\pi^L_{m,n}: S(m,L) \longrightarrow S(n,L),~\qquad~\qquad~ [v]_{B^m_L} \longmapsto [v]_{B^n_L}.
\eqn
The map is well-defined and surjective because every class in $S(n, L)$ has an integer representative, which also represents a class in $S(m, L)$. Its kernel is
\beq
\ker \pi^L_{m, n} = \dfrac{B^n_L \Z^L}{B^m_L \Z^L} \cong S(m-n, L),
\eqn
where the isomorphism follows from multiplication by $B_L^n$, using the nonsingularity of $B_L$. Consequently, the longitudinal projections give the short exact sequence
\beq
{0 \longrightarrow  S(m-n,L) \longrightarrow  S(m,L) \overset{\pi^L_{m,n}}{\longrightarrow} S(n,L) \longrightarrow 0.}
\eqn
In the opposite direction, define the longitudinal embedding
\beq
J^L_{n,m}: S(n, L) \longrightarrow S(m, L),~\qquad~\qquad~ [v]_{B^n_L} \longmapsto [B^{m-n}_Lv]_{B^m_L}.
\eqn

\begin{proposition}[Longitudinal embeddings]~\label{Prop-Sec3.1}
    For $m>n$, the homomorphism
    \beqn
    J^L_{n,m}: S(n, L) \longrightarrow S(m, L),~\qquad~\qquad~ [v]_{B^n_L}  \longmapsto [B^{m-n}_Lv]_{B^m_L}
    \eqnn
    is well-defined and injective. Moreover,
    \beq
    \operatorname{coker}J_{n,m}^{L} \cong S(m - n,L).
    \eqn
\end{proposition}
\begin{proof}
    The map is well-defined since $v - w \in B_L^n\Z^L$ implies $B_L^{m-n} (v - w) \in B^m_L\Z^L$. Suppose $J^L_{n,m} \l( [v] \r) = 0$. Then $B^{m-n}_L v = B^m_Lu$ for some $u \in \Z^L$. Since $B_L$ is nonsingular, cancellation gives $v = B^n_Lu$, and hence $[v]=0$ in $S(n, L)$, proving injectivity. Finally,
    \beqn
    \operatorname{coker}J^L_{n,m} \cong \dfrac{\Z^L}{B_L^{m-n}\Z^L} = S(m-n, L).
    \eqnn
    This proves the proposition.
\end{proof}
For $r\geq m \geq n$, the longitudinal maps satisfy
\beq
{\pi^L_{m,n} \circ \pi^L_{r,m}  = \pi^L_{r,n},~\qquad~\qquad~\qquad~J^L_{m,r} \circ J^{L}_{n,m} = J^L_{n,r}.}
\eqn
Thus, for fixed $L$, the projections define an inverse system and the embeddings define a direct system.

\subsection{Transverse repetition homomorphisms}
Suppose $K = kL$, where $k\geq 1$. Define the repetition map
\beq
P_{L,K}: \Z^L \longrightarrow \Z^K,~\qquad~\qquad~ \l( P_{L,K} v \r)_{r+jL} = v_r~\qquad~\substack{0\leq r<L,\\0\leq j<k}.
\eqn
Thus, $P_{L,K}$ repeats each $L-$periodic vector $k$ times. Since the repetition map commutes with the cyclic shifts, we obtain
\beq
B_KP_{L, K} = P_{L,K} B_L,\qquad~\qquad~B_K^nP_{L, K} = P_{L,K} B_L^n
\eqn
Consequently, repetition induces a well-defined homomorphism
\beq
{\Phi^n_{L,K}: S(n,L) \longrightarrow S(n,K),~\qquad~\qquad~ \l( [v]_{B^n_L} \r) \longmapsto \l[P_{L,K} v \r]_{B^n_K}.}
\eqn
Although $P_{L, K}$ is injective on the integer lattices, the injectivity of the induced homomorphism requires a separate argument.
\begin{theorem}[Injectivity of transverse repetition]~\label{Th-Sec3-InjTransRep}
    For every $n \geq 1$ and $L \mid K$,
    \beq
    \Phi^n_{L,K}: S(n, L) \hookrightarrow S(n,K)
    \eqn
    is injective.
\end{theorem}
\begin{proof}
    Recall that
    \beqn
    S(n, L) \cong M_n/(x^L-1)M_n,~\qquad~\qquad~M_n = \Z[x]/(q(x)^n).
    \eqnn
    Under this identification, transverse repetition corresponds to multiplication by
    \beqn
    h_{L,K}(x) = \dfrac{x^K-1}{x^L-1} = \sum_{j=0}^{k-1}x^{jL}.
    \eqnn
    Since the roots $r_\pm = (3 \pm \sqrt{5})/2$ of $q(x)$ are not roots of unity, we have $\gcd(h_{L,K},q)= 1$ over $\Q[x]$. Consequently, multiplication by $h_{L, K}$ is invertible on $M_n \otimes \Q$, and hence injective on the torsion-free module $M_n$. \\
    Now suppose $\Phi^n_{L, K} \l( [f] \r) = 0$. Then, for some $g \in M_n$,
    \beq
    h_{L,K} f = \l( x^K - 1 \r)g = h_{L, K} \l( x^L - 1 \r)g.
    \eqn
    By injectivity of multiplication by $h_{L, K}$, we obtain $f = \l( x^L - 1 \r)g$. Thus $[f] = 0$ in $S(n, L)$, proving that $\Phi^n_{L,K}$ is injective.
\end{proof}
The repetition homomorphisms satisfy
\beq
{\Phi^n_{K,M} \circ \Phi^n_{L,K} = \Phi^n_{L,M},~\qquad~\qquad~\qquad~ L|K|M. }
\eqn
Thus, for fixed $n$, the groups $S(n, L)$ form a direct system under transverse repetition.

\subsection{Transverse folding homomorphisms}~\label{SubSec-Sec3-TransFoldHomo}
For $K = kL$, with $k \geq 1$, define the folding map
\beq
F_{K,L}: \Z^K \longrightarrow \Z^L,~\qquad~\qquad~(F_{K,L}w)_r = \sum_{j=0}^{k-1}w_{r+jL}, \qquad 0\leq r<L.
\eqn
Thus, folding sums the coordinates belonging to the same residue class modulo $L$. Since $F_{K,L}$ commutes with the cyclic shifts, we have
\beqn
F_{K,L}B_K = B_L F_{K,L},~\qquad~F_{K,L}B_K^n = B_L^n F_{K,L}.
\eqnn
Consequently, folding induces a well-defined homomorphism
\beq
{\Psi^n_{K,L}: S(n, K) \longrightarrow S(n,L),~\qquad~\qquad~\qquad~ [w]_{B^n_K} \longmapsto \l[ F_{K,L} w \r]_{B^n_L}.}
\eqn
The map is surjective because $F_{K, L}$ is surjective on the underlying integer lattices. Since both sandpile groups are finite, its kernel has cardinality
\beq
|\operatorname{ker}\Psi^n_{K,L}| = \dfrac{|S(n,K)|}{|S(n,L)|} = \l( \dfrac{\det B_K}{\det B_L} \r)^n.
\eqn
Furthermore, the repetition and folding maps satisfy $F_{K,L}P_{L,K}=kI$, which immediately gives
\beq
{\Psi^n_{K, L} \circ \Phi^n_{L, K} = k \operatorname{id}_{S(n,L)},~\qquad~\qquad~\qquad~ k = \dfrac{K}{L}.}~\label{Eq-Sec3-RepFoldMap}
\eqn
In particular, if $\gcd(k,|S(n,L)|)=1$, multiplication by $k$ is an automorphism of $S(n,L)$. Hence the repetition embedding $\Phi_{L, K}^{n}$ admits a left inverse and therefore splits. Finally, the folding homomorphisms satisfy
\beq
{\Psi_{M,L}^{n} =\Psi_{K,L}^{n} \circ \Psi_{M,K}^{n},~\qquad~\qquad~\qquad~L\mid K\mid M.}
\eqn
Thus, for fixed $n$, the groups $S(n, L)$ form an inverse system under transverse folding.

\subsection{Compatibility of the Four Families of Maps}
The longitudinal and transverse homomorphisms introduced above satisfy the following compatibility relations.
\begin{theorem}[Compatibility Theorem]~\label{Th-Sec3-Compatibility}
    Let $m> n$ and $L|K$. Then
    \begin{equation}
        {
            \begin{aligned}
                \pi_{m,n}^{K}\circ\Phi_{L,K}^{m} &= \Phi_{L,K}^{n}\circ\pi_{m,n}^{L}, \\
                J_{n,m}^{K}\circ\Phi_{L,K}^{n}   &= \Phi_{L,K}^{m}\circ J_{n,m}^{L}, \\
                \pi_{m,n}^{L}\circ\Psi_{K,L}^{m} &= \Psi_{K,L}^{n}\circ\pi_{m,n}^{K}, \\
                J_{n,m}^{L}\circ\Psi_{K,L}^{n}   &= \Psi_{K,L}^{m}\circ J_{n,m}^{K}.
            \end{aligned}
        }
    \end{equation}
\end{theorem}
\begin{proof}
    The compatibility of longitudinal projections with transverse repetition and folding follows directly from their definitions, since both compositions act identically on representatives. For the longitudinal embeddings, recall that
    \beqn
    B_K P_{L,K} = P_{L,K}B_L,~\qquad~\qquad~F_{K,L}B_K=B_LF_{K,L}.
    \eqnn
    Consequently
    \beqn
    B_K^{m-n}P_{L,K} = P_{L,K}B_L^{m-n},~\qquad\qquad~F_{K,L}B_K^{m-n} = B_L^{m-n}F_{K,L}.
    \eqnn
    These identities establish the remaining two compatibility relations. Equivalently, the compatibility
    follows from the tensor-product presentation
    \beq
    S(n, L) \cong M_n \otimes_\Lambda \Lambda/(x^L-1),
    \eqn
    because the longitudinal and transverse homomorphisms are induced by compatible operations on the corresponding modules.
\end{proof}
The theorem establishes that longitudinal and transverse changes commute at every finite stage. However, this compatibility does not necessarily imply that the corresponding iterated direct and inverse limits commute. 
These four homomorphisms also admit natural graph-theoretic interpretations. Longitudinal projection corresponds to collapsing the terminal layers of a larger cylinder into the sink, whereas longitudinal embedding identifies the smaller cylinder with the final layers of a larger one, which are closed under outgoing edges. For $L\mid K$, the transverse graphs are related by a cyclic covering of degree $K/L$. 
Their composition gives multiplication by the covering degree, as expressed in Eq.~\eqref{Eq-Sec3-RepFoldMap}. Ref~\cite{Reiner_2014} relates graph coverings and critical-group homomorphisms.

\section{Arithmetic Structure and Longitudinal Completion}~\label{Sec-Arith_Struc_Long_Compl}

\subsection{Determinant and connection with wheel graphs}
For $L\geq 3$, the transverse operator $B_L$ is the reduced Laplacian of a wheel graph whose central vertex is taken as the sink. Consequently, the case $n=1$ is related to the classical critical-group computation for wheel graphs~\cite{Biggs_1999}. Set
\beq
D_L := \det B_L = r_+^L + r_-^L -2,~\qquad~\quad~r_\pm=\frac{3\pm\sqrt5}{2}.
\eqn
This formula agrees with the determinant obtained in our earlier study~\cite{Quadir_arXiv2026}. Since $r_+ > 1$ and $r_- = r_+^{-1}$, the determinant is strictly increasing with $L$. For arbitrary longitudinal depth,
\beq
|S(n,L)|=D_L^n.
\eqn
Thus the finite-group cardinality is determined by the determinant of the transverse operator, while its prime divisors govern the corresponding longitudinal $p$-adic completion.

\subsection{The Longitudinal Inverse Limit}
For a fixed circumference $L$, define the longitudinal inverse limit,
\beq
\widehat{S}_L = \varprojlim_n S(n,L) = \varprojlim_n \dfrac{\Z^L}{B_L^n\Z^L}
\eqn
where the bonding maps are the longitudinal projections. This is the completion of $\Z^L$ with respect to the filtration
\beqn
\Z^L \supseteq B_L\Z^L \supseteq B_L^2\Z^L \supseteq\cdots.
\eqnn
Since the finite-stage groups are finite and the bonding maps are surjective, $\widehat{S}_L$ is a compact profinite Abelian group. For each prime $p$, let $\overline{B}_{L,p}$ denote the reduction of $B_L~modulo~p$, and define
\beq
c_p(L) = \dim_{\F_p}\ker\l( \overline{B}_{L,p}^{L} \r).
\eqn
The exponent $L$ is sufficient because the kernels of successive powers stabilize in an $L$-dimensional vector space. Thus, $c_p(L)$ is the dimension of the generalized zero-eigenspace of $\overline{B}_{L,p}$.

\begin{theorem}[Longitudinal completion]~\label{Th-Sec4-LongCompletion}
    For each fixed $L$,
    \beq
    {\widehat{S}_L \cong \prod_{p\mid D_L} \Z_p^{c_p(L)}}
    \eqn
    where $D_L=\det B_L$. In particular, $\widehat{S}_L$ is a compact, profinite, torsion-free Abelian group.
\end{theorem}
\begin{proof}
    Let $V_p = \Z^L_p$. The pro-$p$ factor of the longitudinal inverse limit is
    \beqn
    \varprojlim_n V_p/B_L^nV_p
    \eqnn
    By the Fitting decomposition of $\overline{B}_{L,p}$ over $\F_p$, together with the lifting of coprime factors over $\Z_p$, there exists a $B_L$-invariant decomposition,
    \beq
    V_p = V_p^{(0)} \oplus V_p^{(\mathrm{inv})}.
    \eqn
    Here $V_p^{(0)}$ is free of rank $c_p(L)$, the reduction of $B_L$ is nilpotent on $V_p^{(0)}/pV_p^{(0)}$, and $B_L$ is invertible on $V_p^{(inv)}$. The invertible component contributes trivially to the inverse limit. On $V_p^{(0)}$, nilpotence modulo $p$ implies that, for some $r \geq 1$,
    \beq
    B_L^{rk}V_p^{(0)} \subseteq p^kV_p^{(0)}~\qquad~(k \geq 1).
    \eqn
    Conversely, since $B_L$ is nonsingular over $\Q$, every $B^n_LV_p^{(0)}$ has finite index in $V_p^{(0)}$, and hence contains $p^sV_p^{(0)}$ for some $s$. Thus the filtrations defined by $B^n_L$ and $p^k$ are cofinal, giving
    \beq
    \varprojlim_n V_p^{(0)} / B_L^n V_p^{(0)} \cong V_p^{(0)} \cong \Z_p^{c_p(L)}.
    \eqn
    If $p \nmid D_L$, then $B_L$ is invertible over $\Z_p$, so the corresponding component is trivial. Taking the product over all primes dividing $D_L$ proves the stated decomposition. Torsion-freeness follows from that of $\Z_p$.
\end{proof}

\subsection{Explicit calculation of the $p$-adic ranks}
The polynomial representation permits a more precise determination of $c_p(L)$. Recall
\beqn
q(x)=x^2-3x+1.
\eqnn
Since multiplication by $B_L$ differs from multiplication by $q(x)$ by an invertible factor in $\F_p[x]/(x^L-1)$, the rank $c_p(L)$ equals the dimension of the generalized $q$-primary component of this quotient. \\
For $p \neq 5$, let $d_p$ denote the multiplicative order of $x$ in the finite algebra
\beqn
\F_p[x]/(q(x))
\eqnn
This order is finite because $q(0)=1$, so $x$ is invertible. The following calculation uses standard properties of polynomial orders and root multiplicities over finite fields~\cite{Lidl_1997}.

\begin{proposition}[Explicit $p$-Adic Ranks]~\label{Prop-Sec4-ExpAdicRank}
    For $p \neq 5$,
    \beq
    {
        c_p(L) = \begin{cases}
            2p^{v_p(L)}, & d_p\mid L,\\
            0,           &  d_p\nmid L.
            \end{cases}
        }~\label{Eq-padic_n5}
    \eqn
    For $p = 5$,
    \beq
    {
    c_5(L) = \begin{cases}
        5^{v_5(L)}, &   2\mid L,\\
        0,          &   2\nmid L.
        \end{cases}
    }~\label{Eq-padic_5}
    \eqn
    Here $v_p(L)$ denotes the $p$-adic valuation of $L$.
\end{proposition}
\begin{proof}
    Write $L = p^au$, where $p\nmid u$. In $\F_p[x]$,
    \beqn
    x^L-1=(x^u-1)^{p^a}.
    \eqnn
    For $p \neq 5$, the polynomial $q(x) = x^2 -3x +1$ is separable, with two reciprocal roots of multiplicative order $d_p$. Since $x^u-1$ is separable, both roots occur in $x^L-1$ with multiplicity $p^a$ precisely when $d_p\mid L$. Hence the generalized zero-eigenspace has dimension $2p^a$ in this case and dimension zero otherwise. \\
    For $p=5$, we have $q(x)\equiv (x+1)^2 (\mod{5})$. The root $-1$ occurs in $x^L-1$ precisely when $L$ is even, with multiplicity $5^{v_5(L)}$. This completes the proof.
\end{proof}
The generalized zero-eigenspace is essential here. For example, when $L = 6$ and $p = 2$,
\beqn
\dim_{\F_2}\ker\overline{B}_{6,2}=2,~\qquad\qquad~c_2(6)=\dim_{\F_2}\ker\left(\overline{B}_{6,2}^{6}\right)=4.
\eqnn
Thus, the ordinary kernel alone does not determine the $p$-adic rank of the longitudinal completion.

\begin{proposition}[Finite-level $p$-Ranks]
    For a prime $p$, define
    \beqn
    r_p(n,L) = \dim_{\F_p}S(n,L)/pS(n,L).
    \eqnn
    Then
    \beq
    r_p(n,L) = \deg \gcd_{\F_p[x]} \l( q(x)^n, x^L-1 \r).
    \eqn
    More explicitly, for $p\neq5$,
    \beq
    r_p(n,L) =
        \begin{cases}
            2\min\{n,p^{v_p(L)}\},&d_p\mid L,\\
            0,&d_p\nmid L,
        \end{cases}
    \eqn
    whereas
    \beq
    r_5(n,L) =
        \begin{cases}
            \min\{2n,5^{v_5(L)}\},&2\mid L,\\
            0,&2\nmid L.
        \end{cases}
    \eqn
\end{proposition}
\begin{proof}
    By Theorem~\ref{Th-Sec2-PolyRep},
    \beqn
    S(n,L)/pS(n,L) \cong \dfrac{\F_p[x]}{(q^n,x^L-1)}.
    \eqnn
    Its dimension equals the degree of the greatest common divisor. Writing $L=p^au$, with $p\nmid u$, gives $x^L-1=(x^u-1)^{p^a}$. The stated formulas follow from the factorization of $q$ over $\F_p$, as in Proposition~\ref{Prop-Sec4-ExpAdicRank}.
\end{proof}

\section{Transverse Direct and Inverse Limits}~\label{Sec-Trans_Dir_Inv_Lim}
We now fix the longitudinal depth $n$ and allow the circumference $L$ to vary over the positive integers ordered by divisibility. The transverse repetition maps define a direct system, while folding defines an inverse system. Both limits can be determined using the polynomial module
\beqn
M_n = \Z[x]/(q(x)^n),~\qquad~\qquad~ q(x) = x^2 - 3x + 1.
\eqnn

\subsection{The Transverse Direct Limit}
Fix $n \geq 1$ and consider
\beq
D_n = \varinjlim_L  S(n,L).
\eqn
Recall that $M_n \cong \Z^{2n}$. Let $V_n = M_n \otimes_{\Z}\Q$, so that
\beq
V_n/M_n \cong \l( \Q/\Z\r)^{2n}.
\eqn
Since the roots of $q(x)$ are not roots of unity, multiplication by $x^L-1$ is invertible on $V_n$. Thus, for every $L\geq1$, define
\beq
\psi_L: S(n, L) \longrightarrow V_n/M_n,~\qquad~\qquad~ [f] \longmapsto \l[ \dfrac{f}{x^L-1} \r].
\eqn
These maps are injective and satisfy
\beq
{\psi_K \circ \Phi_{L, K}^{n} = \psi_L,~\qquad~L\mid K.}
\eqn
\begin{theorem}[Fixed-Depth Transverse Direct Limit]~\label{Th-Sec5-FixDepthTransDirLim}
    For every $n\geq 1$,
    \beq
    {D_n = \varinjlim_L S(n, L) \cong V_n/M_n \cong \l( \Q/\Z \r)^{2n}.}
    \eqn
\end{theorem}
\begin{proof}
    The compatible maps $\psi_L$ constructed above induce an injection $D_n \hookrightarrow V_n/M_n$. To prove surjectivity, let $\alpha = [v/m] \in V_n/M_n$, where $v \in M_n$ and $m\geq 1$. Since $M_n/mM_n$ is a finite ring and $x$ is a unit, there exists $L\geq 1$ such that $x^L-1= mc$ for some $c \in M_n$, and define $f=cv$. Since multiplication by $x^L-1$ is invertible on $V_n$, multiplication by $c$ is also invertible. Consequently,
    \beqn
    \psi_L\l( [f] \r) = \l[ \dfrac{cv}{x^L-1} \r] = \l[\dfrac{v}{m} \r] = \alpha
    \eqnn
    in $V_n/M_n$, which completes the surjectivity.
\end{proof}
In particular, $D_n$ is a divisible torsion group, with $p$-primary component
\beq
D_n [p^\infty] \cong \l( \Q_p/\Z_p \r)^{2n}.
\eqn

\subsection{The Transverse Inverse Limit}
For fixed $n \geq 1$, consider the inverse limit under transverse folding,
\beq
H_n = \varprojlim_L S(n, L).
\eqn
Since folding corresponds to the natural quotient homomorphism, writing $I_L = (x^L-1)M_n$, we have
\beqn
H_n = \varprojlim M_n/I_L.
\eqnn

\begin{theorem}[Fixed-depth transverse inverse limit]~\label{Th-Sec5-FixDepthTransInvLim}
    For every $n \geq 1$,
    \beq
    {H_n = \varprojlim_L S(n, L) \cong \widehat{M}_n \cong \widehat{\Z}^{2n}.}
    \eqn
\end{theorem}
\begin{proof}
    Since $M_n/I_L$ is finite, for every $L$ there exists $m\geq1$ such that $mM_n\subseteq I_L$. Conversely, because $x$ has finite multiplicative order in $M_n/mM_n$, for every $m$ there exists $L$ satisfying $I_L\subseteq mM_n$. Hence the filtrations $\{I_L\}$ and $\{mM_n\}$ are cofinal, giving
    \beqn
    H_n \cong \varprojlim_mM_n/mM_n = \widehat{M}_n \cong \widehat{\Z}^{2n}.
    \eqnn
\end{proof}

\subsection{Interpretation through Toral Automorphisms}
The preceding limits admit a natural interpretation in algebraic dynamics. Consider the torus
\beqn
\T_n = (M_n \otimes_{\Z}\R)/M_n \cong (\R/\Z)^{2n},
\eqnn
and let $\tau_n$ denote the automorphism induced by multiplication by $x$. The embedding $\psi_L$ identifies the sandpile group with the fixed points of its $L$-th iterate
\beq
S(n, L) \cong \text{Fix}(\tau^L_n).
\eqn
Since $\tau_n$ has no root-of-unity eigenvalues, its periodic points are precisely the torsion points of $\mathbb T_n$. Consequently,
\beqn
\varinjlim_LS(n,L) \cong \operatorname{Per}(\tau_n) = \operatorname{Tor}(\mathbb T_n).
\eqnn
This is a standard property of toral automorphisms with no root-of-unity eigenvalues~\cite{Schmidt_1995}.
For $n=1$, multiplication by $x$ on the basis $(1,x)$ is represented by
\beqn
\begin{pmatrix}
    0   &   -1\\
    1   &   3
\end{pmatrix},
\eqnn
which is integrally conjugate to the classical cat-map matrix
\beqn
\begin{pmatrix}
    2   &   1\\
    1   &   1
\end{pmatrix}.
\eqnn
Thus the transverse direct limit can be interpreted as the group of periodic points of a toral automorphism, while the transverse inverse limit is its corresponding profinite completion construction. The same arguments apply to any finite-rank free Abelian module equipped with an automorphism having no root-of-unity eigenvalues. In particular, the transverse limits have distinct algebraic structures:
\beq
{ D_n \cong (\Q/\Z)^{2n},~\qquad~\qquad~ H_n \cong \widehat{\Z}^{2n}}.
\eqn
The former is a divisible torsion group, whereas the latter is compact, profinite, and torsion-free. This distinction will play an important role in the mixed-limit comparisons.

For any monic polynomial $f\in \Z[x]$ of degree $d$, with $f(0) = \pm1$ and no root-of-unity zeros, the same argument applies to $M_{f,n}=\Z[x]/(f^n)$, yielding transverse direct and inverse limits isomorphic to $(\Q/\Z)^{dn}$ and $\widehat{\Z}^{dn}$, respectively.

\section{The First Mixed Limits and Failure of Commutation}~\label{Sec-First_Mix_Lim}

\subsection{Construction of the comparison map}
We first consider the mixed limiting procedures involving longitudinal projections $\pi$ and transverse repetition homomorphisms $\Phi$. Define
\beqr
\A = \varinjlim_L\varprojlim_n S(n,L) = \varinjlim_L \widehat{S}_L, \\
\B = \varprojlim_n\varinjlim_L S(n,L) = \varprojlim_n D_n.
\eqnr
By Theorem~\ref{Th-Sec3-Compatibility}, the longitudinal projections commute with transverse repetition, yielding a canonical comparison homomorphism
\beq
\Theta:\A \longrightarrow \B.
\eqn
Explicitly, an element of $\widehat{S}_L$ is represented by a compatible sequence $(a_n)_{n\geq 1}$, where $a_n\in S(n, L)$ and $\pi_{n+1,n}^{L}(a_{n+1}) = a_n$. Let $\iota_L^n: S(n, L)\to D_n$ denote the canonical transverse direct-limit map. Then $\Theta$ is induced by
\beq
\Theta_L\l((a_n)_{n\geq 1}\r) = \bigl(\iota_L^n(a_n)\bigr)_{n\geq 1}.
\eqn
The finite-stage compatibility relations ensure that $\Theta$ is well-defined on $\A$.

\subsection{Injectivity of the Comparison Map}
\begin{theorem}[Injectivity of the Comparison Map]~\label{Th-Sec6-InjCompMap}
    The canonical comparison homomorphism
    \beq
    {\Theta:\varinjlim_L\varprojlim_n S(n,L) \longrightarrow \varprojlim_n\varinjlim_L S(n,L)}
    \eqn
    is injective.
\end{theorem}
\begin{proof}
    Let $a, b\in A$ satisfy $\Theta(a)=\Theta(b)$, with representatives
    \beqn
    a = (a_n)_n\in \widehat{S}_L,~\qquad~\qquad~b = (b_n)_n\in \widehat{S}_K.
    \eqnn
    Set $M=\operatorname{lcm}(L, K)$. Equality of their images implies
    \beq
    \iota_M^n \bigl(\Phi_{L,M}^n(a_n) \bigr) = \iota_M^n \bigl(\Phi_{K,M}^n(b_n)\bigr)
    \eqn
    for every $n$. Since $\iota_M^n$ is injective by Theorem~\ref{Th-Sec3-InjTransRep},
    \beqn
    \Phi_{L,M}^n(a_n)=\Phi_{K,M}^n(b_n)
    \eqnn
    Thus both sequences represent the same element of $\widehat{S}_M$, and hence $a=b$ in $\A$. Therefore $\Theta$ is injective.
\end{proof}

\subsection{Intrinsic Characterization of the Image}
The target group $\B$ carries a natural action of $\Lambda = \Z[x,x^{-1}]$, induced by multiplication by $x$ on the polynomial modules. For $f \in \Lambda$, write
\beqn
\B[f] = \ker(f: \B \to \B).
\eqnn

\begin{theorem}[Image of the Comparison Map]
    The image of $\Theta$ is precisely the subgroup of elements possessing a uniform finite transverse period
    \beq
    \boxed{\im~\Theta = \bigcup_{L\geq 1} \B[x^L-1].}
    \eqn
\end{theorem}
\begin{proof}
    Every element of $\im\Theta$ is represented by a compatible sequence at some fixed circumference $L$. Since $x^L = 1$ in $S(n, L)$, its image is annihilated by $x^L-1$. Conversely, suppose $\alpha=(\alpha_n)_n \in \B$ satisfies $(x^L-1) \alpha = 0$ for some $L$. By the embedding $\psi_L$ constructed in Section~\ref{Sec-Trans_Dir_Inv_Lim},
    \beqn
    \im~\psi_L = \ker(x^L-1 : D_n \to D_n).
    \eqnn
    Thus each $\alpha_n$ has a unique representative $a_n \in S(n,L)$. Compatibility of $(\alpha_n)_n$, together with injectivity of $\psi_L$, implies
    \beqn
    \pi_{n+1,n}^L(a_{n+1})=a_n.
    \eqnn
    Hence $(a_n)_n \in \widehat{S}_L$, and its image under $\Theta$ is $\alpha$. This proves the result.
\end{proof}
Consequently, the obstruction to surjectivity is the possible absence of a uniform transverse period, even when every finite longitudinal component admits a transverse representation.

\subsection{Structure of the Target Group}~\label{Subsec-Sec6-StrucTargetGrp}
By Theorem~\ref{Th-Sec5-FixDepthTransDirLim},
\beqn
D_n \cong V_n/M_n \cong \l( \Q/\Z \r)^{2n}.
\eqnn
With respect to the integral basis of $M_n$, the longitudinal bonding map $D_{n+1} \longrightarrow D_n$ forgets the final two coordinate classes. Consequently,
\beq
{ \B = \varprojlim_n D_n \cong \prod_{j=0}^\infty \l( \Q/\Z \r)^2.}
\eqn
In particular, $\B$ contains nonzero torsion elements of every prime order.

\subsection{Failure of Mixed-Limit Commutation}
\begin{theorem}[Failure of Mixed-Limit Commutation]~\label{Th-Sec6-FailMixLimComm}
    The canonical comparison homomorphism
    \beqn
    \Theta: \varinjlim_L \varprojlim_n S(n,L) \longrightarrow \varprojlim_n \varinjlim_L S(n,L)
    \eqnn
    is injective but not surjective. Moreover,
    \beq
    \im~\Theta \cap \operatorname{Tor}(\B) = \{ 0 \}.
    \eqn
\end{theorem}
\begin{proof}
    Injectivity follows from Theorem 6.1. By Theorem 4.1
    \beqn
    \widehat{S}_L \cong \prod_{p\mid D_L} \Z_p^{c_p(L)}
    \eqnn
    is torsion-free for every $L$. Since the transverse repetition maps are injective, their direct limit $\A$ is also torsion-free. Hence $\im~\Theta$ contains no nonzero torsion elements. On the other hand, $ \B \cong \prod_{j\geq 0}(\Q/\Z)^2$ contains nonzero torsion. Therefore $\Theta$ cannot be surjective.
\end{proof}

\subsection{Prime-Dependent Transverse-Period Obstructions}
The minimum transverse periods can be determined using the multiplicative orders of polynomials over finite fields~\cite{Lidl_1997}. In the case $n = 1$, these periods are also related to the arithmetic dynamics of the classical cat map~\cite{Dyson_1992}.
For a prime $p$, consider the compatible family
\beq
\alpha^{(p)} = \l( \alpha_n^{(p)} \r)_{n \geq 1} \in \B,~\qquad~\qquad~\alpha_n^{(p)} = \l[ \dfrac{1}{p} \r] \in V_n/M_n.
\eqn
Each $\alpha_n^{(p)}$ has order $p$. Let $L_{\min}^{(p)}(n)$ denote the minimum circumference at which $\alpha_n^{(p)}$ can be represented.
\begin{theorem}[Prime-Dependent Minimum Width]
    For $p\neq 5$, let $d_p$ be the multiplicative order of $x$ in $\F_p[x]/(q(x))$. Then
    \begin{equation}
        \boxed{
        \begin{aligned}
            L_{\min}^{(p)}(n) &= d_p p^{\lceil \log_p n \rceil},~~~~\qquad~p\neq 5 \\
            L_{\min}^{(5)}(n) &= 2 \cdot 5^{\lceil \log_5(2n) \rceil},~\qquad~ p = 5.
        \end{aligned}
        }
    \end{equation}
\end{theorem}
\begin{proof}
    By the embedding $\psi_L$ of Section~\ref{Sec-Trans_Dir_Inv_Lim}, the element $\alpha_n^{(p)}=[1/p]$ is represented at circumference $L$ precisely when
    \beqn
    \dfrac{x^L-1}{p} \in M_n,
    \eqnn
    which is equivalent to
    \beq
    q(x)^n \mid x^L -1~\qquad~\text{in~} \F_p[x].
    \eqn
    Write $L=p^au$, where $p\nmid u$. In characteristic $p$,
    \beqn
    x^L - 1 = (x^u - 1)^{p^a}.
    \eqnn
    For $p\neq 5$, the polynomial $q(x)$ is separable, and its roots have multiplicative order $d_p$. Thus, $q(x)^n \mid x^L - 1$ precisely when $d_p\mid L$, and $p^{v_p(L)} \geq n$, giving
    \beqn
    L_{\min}^{(p)}(n) = d_p p^{\lceil \log_p n\rceil}.
    \eqnn
    For $p=5$, we have $q(x) = (x+1)^2~(\mod{5})$. The required divisibility holds precisely when $L$ is even and $5^{v_5(L)} \geq 2n$, yielding
    \beqn
    L_{\min}^{(5)}(n) = 2\cdot 5^{\lceil \log_5(2n) \rceil}.
    \eqnn
    This completes the proof.
\end{proof}
In particular, since $d_2 = 3$ and $d_3 = 4$,
\beqr
L_{\min}^{(2)}(n) &= 3\cdot2^{\lceil\log_2 n\rceil},~\qquad\qquad~L_{\min}^{(3)}(n) &= 4\cdot3^{\lceil\log_3 n\rceil}.
\eqnr
Thus, for every prime $p$, the minimum transverse circumference diverges as $n \to \infty$. Consequently, each compatible family $\alpha^{(p)}$ provides an explicit arithmetic obstruction to the surjectivity of $\Theta$.

The multiplicative order $d_p$ also has a dynamical interpretation. Multiplication by $x$ in $\F_p[x]/(q)$ is represented by the reduction of the classical cat-map matrix
\beqn
C=
\begin{pmatrix}
    2&1\\
    1&1
\end{pmatrix}.
\eqnn
Hence $d_p$ equals the order of $C$ modulo $p$. For odd primes $p\neq5$,
\beq
d_p=\dfrac{\pi(p)}2,
\eqn
where $\pi(p)$ denotes the Pisano period.

\subsection{Density of the Comparison Map}
Equip each $D_n$ with the discrete topology and $\B = \varprojlim_nD_n$ with the corresponding inverse-limit topology.
\begin{theorem}[Dense Proper Image]~\label{Th-Sec6-DensePropImg}
    The canonical comparison homomorphism $\Theta: \A \longrightarrow \B$ has dense, proper image. That is
    \beq
    \overline{\Theta(\A)} = \B,~\qquad~\Theta(A) \neq \B.
    \eqn
\end{theorem}
\begin{proof}
    Properness follows from Theorem~\ref{Th-Sec6-FailMixLimComm}. Let $\alpha = (\alpha_n)_{n\geq 1} \in \B$ and fix $N \geq 1$. Since $D_N = \varinjlim_L S(N,L)$, there exists a circumference $L$ and an element $a_N \in S(N,L)$ representing $\alpha_N$. By surjectivity of the longitudinal projections, $a_N$ extends to a compatible sequence $a\in\widehat S_L$. Its image satisfies
    \beqn
    \Theta(a)_n = \alpha_n,~\qquad~\qquad~ 1 \leq n \leq N.
    \eqnn
    Thus, every element of $\B$ can be approximated on arbitrarily many initial coordinates of $\Theta(\A)$. Since these finite-coordinate conditions form a neighborhood basis for the inverse-limit topology, $\Theta(\A)$ is dense in $\B$. Together with properness, this completes the proof.
\end{proof}
The failure of surjectivity is therefore an infinite-level obstruction: every finite longitudinal truncation admits a transverse representation, but a single circumference need not represent the entire compatible family.

\section{The Remaining Limiting Regimes}~\label{Sec-Remain_Lim_Regime}
We now examine the remaining combinations of direct and inverse limits. The compatibility relations established in Theorem~\ref{Th-Sec3-Compatibility} allow the construction of both same-direction and opposite mixed limiting systems.

\subsection{Commutation of Same-Direction Limits}
Unlike the mixed limiting procedures considered in Section~\ref{Sec-First_Mix_Lim}, the same-direction limits commute canonically and admit explicit algebraic descriptions.
\begin{theorem}[Commutation of Same-Direction Limits]~\label{Th-Sec7-CommSameDirectionLimit}
    The direct-direct iterated limits commute canonically, with
    \beq
    {\varinjlim_n\varinjlim_L S(n,L) \cong \varinjlim_L\varinjlim_n S(n,L) \cong \bigoplus_{j = 0}^{\infty}(\Q/\Z)^2.}
    \eqn
    Similarly, the inverse-inverse iterated limits commute canonically, with
    \beq
    {\varprojlim_n\varprojlim_L S(n,L) \cong \varprojlim_L\varprojlim_n S(n,L) \cong \prod_{j = 0}^{\infty}\widehat{\Z}^{2}.}
    \eqn
\end{theorem}
\begin{proof}
    The canonical commutation follows from the universal properties of direct and inverse limits in the category of Abelian groups. For the direct limits, Theorem~\ref{Th-Sec5-FixDepthTransDirLim} gives
    \beqn
    D_n  =  \varinjlim_L S(n, L) \cong V_n/M_n \cong (\Q/\Z)^{2n}.
    \eqnn
    Since $b=-x^{-1}q$ and $-x^{-1}$ is a unit in $M_{n+1}$, multiplication by $b$ and $q$ embed $M_n$ into the same subgroup $qM_{n+1}$. This subgroup is a direct summand with a compatibility basis consisting of $1$ and $x$. Consequently,
    \beqn
    \varinjlim_n D_n \cong \bigoplus_{j \geq 0} \l( \Q/\Z \r)^2.
    \eqnn
    For the inverse limits, Theorem~\ref{Th-Sec5-FixDepthTransInvLim} identifies $H_n = \varprojlim_L S(n,L)\cong\widehat{\Z}^{2n}$. The longitudinal projections correspond to reduction modulo $q(x)^n$, which removes the final two coordinate classes in the basis of Section~\ref{SubSec-Sec2-StrucPolyModule}. Therefore,
    \beqn
    \varprojlim_n H_n \cong \prod_{j\geq 0} \widehat{\Z}^2.
    \eqnn
    This proves both identities.
\end{proof}

\subsection{The Opposite Mixed Comparison}
We now consider the mixed limiting procedures involving longitudinal embeddings $J$ and transverse folding homomorphisms $\Psi$. Define
\beqr
\A' & =  \varinjlim_n\varprojlim_L S(n,L)  =  \varinjlim_n H_n,\\
\B' & =  \varprojlim_L\varinjlim_n S(n,L)  =  \varprojlim_L E_L,
\eqnr
where $H_n = \varprojlim_L S(n,L)$ and $E_L = \varinjlim_n S(n,L)$. By Theorem~\ref{Th-Sec3-Compatibility}, the longitudinal embeddings commute with transverse folding, inducing a canonical comparison homomorphism
\beq
{ \Omega: \A' \longrightarrow \B'.}
\eqn
Explicitly, if $a = (a_L)_L\in H_n$, then $\Omega$ is induced by
\beqn
\Omega_n((a_L)_L) = \bigl(j_n^L(a_L)\bigr)_L,
\eqnn
where $j_n^L: S(n,L)\longrightarrow E_L$ denotes the canonical longitudinal direct-limit map. \\
By Theorem~\ref{Th-Sec5-FixDepthTransInvLim}, $H_n \cong \widehat{M}_n$. As in the proof of Theorem~\ref{Th-Sec7-CommSameDirectionLimit}, the longitudinal embeddings become multiplication by $q(x)$ after a compatible change of coordinates. These maps are split injections, each adding a complementary summand $\widehat{\Z}^{2}$. Consequently,
\beq
{\A' \cong \bigoplus_{j = 0}^{\infty} \widehat{\Z}^{2}}
\eqn
as an abstract Abelian group. In particular, every element of $A'$ is represented at some finite longitudinal depth.

\begin{theorem}[Injectivity of the Opposite Comparison]~\label{Th-Sec7-InjOppCompar}
    The canonical comparison homomorphism
    \beq
    { \Omega: \varinjlim_n \varprojlim_L S(n,L) \longrightarrow \varprojlim_L\varinjlim_n S(n,L)}
    \eqn
    is injective.
\end{theorem}
\begin{proof}
    Let $a,b\in \A'$ satisfy $\Omega(a) = \Omega(b)$, and choose representatives at longitudinal depths $n$ and $m$, respectively. Setting $N = \max(n,m)$, both elements can be represented in $H_N$ by transverse-compatible families $a' = (a'_L)_L$ and $b'  =  (b'_L)_L$. For every circumference $L$,
    \beqn
    j_N^L(a'_L)  =  j_N^L(b'_L)~\qquad~\qquad~\text{in }E_L.
    \eqnn
    Since the longitudinal embeddings are injective by Proposition~\ref{Prop-Sec3.1}, the canonical maps $j_N^L$ are also injective. Hence $a'_L  =  b'_L$ for every $L$, implying $a'  =  b'$ in $H_N$. Therefore $a  =  b$ in $A'$, proving injectivity.
\end{proof}

\subsection{Intrinsic Characterization of the Image}
The target $\B'$ carries a natural action of $\Lambda=\Z[x,x^{-1}]$. For $f\in\Lambda$, write
\beqn
\B' [f] = \ker(f: \B' \to \B').
\eqnn

\begin{theorem}[Image of the Opposite Comparison]~\label{Th-Sec7-ImgOppComp}
    The image of $\Omega$ is precisely the $q$-power-torsion subgroup:
    \beq
    \boxed{
    \im~\Omega = \bigcup_{N\geq 1}\B'[q(x)^N].
    }
    \eqn
\end{theorem}
\begin{proof}
    Every element of $\im~\Omega$ is represented by a transverse-compatible family at some fixed longitudinal depth $N$. Since $q(x)^N = 0$ in $S(N, L)$, its image is annihilated by $q(x)^N$. Conversely, suppose $\beta = (\beta_L)_L \in B'$ satisfies $q(x)^N\beta = 0$ for some $N$. Let
    \beqn
    R_L = \Z[x]/(x^L-1),~\qquad~b(x)=-x^{-1}q(x).
    \eqnn
    The longitudinal direct limit has the natural realization
    \beqn
    E_L \cong R_L[b^{-1}]/R_L.
    \eqnn
    Indeed, the homomorphism
    \beqn
    S(n,L) = R_L/b^nR_L \longrightarrow R_L[b^{-1}]/R_L,~\qquad~\qquad [v] \longmapsto [b^{-n}v],
    \eqnn
    is injective and compatible with the longitudinal embeddings, which are induced by multiplication by $b$. Passing to the direct limit gives the stated identification.
    \beqn
    \ker(q(x)^N:E_L\to E_L) = b^{-N}R_L/R_L = \im~j_N^L.
    \eqnn
    Thus every $\beta_L$ has a unique representative $b_L \in S(N, L)$. By compatibility with transverse folding and injectivity of $j_N^L$,
    \beqn
    \Psi_{K,L}^N(b_K) = b_L,~\qquad~L\mid K.
    \eqnn
    Hence $(b_L)_L \in H_N$, and its image under $\Omega$ is $\beta$. This proves the theorem.
\end{proof}

\subsection{Failure of the Opposite Mixed-Limit Commutation}
We first establish a structural torsion obstruction.
\begin{lemma}[Torsion in the Target Group]~\label{Lem-Sec7-TorsionTargetGrp}
    For every prime $p$,
    \beq
    { \B'[p] \neq \{ 0\}. }
    \eqn
\end{lemma}
\begin{proof}
    The longitudinal direct limit admits the realization
    \beqn
    E_L \cong \bigcup_{n\geq 1} \ker(B_L^n:\mathbb{T}^L \to \mathbb{T}^L),
    \eqnn
    where $\mathbb{T}^L = (\mathbb{R}/\mathbb{Z})^L$. Restricting to elements annihilated by $p$ gives
    \beqn
    E_L[p] \cong \ker\big((B_L\bmod p)^L:\F_p^L \to \F_p^L\big),
    \eqnn
    the generalized zero-eigenspace of $B_L$ modulo $p$, of dimension $c_p(L)$. Under the identification $\F_p^L \cong \F_p[x]/(x^L-1)$, this is the generalized $q$-primary component. For $L\mid K$, transverse folding corresponds to polynomial reduction modulo $x^L-1$, which maps these primary components surjectively by the Chinese remainder theorem.
    Indeed, for every irreducible factor $g$ of $q$ over $\F_p$, the corresponding primary components of the two polynomial quotient rings have the form $\F_p[x]/(g^{e_K})$ and $\F_p[x]/(g^{e_L})$, where $e_K \geq e_L$. Folding restricts to the natural surjective reduction between these components.
    Thus the maps
    \beqn
    E_K[p] \longrightarrow E_L[p]
    \eqnn
    are surjective. For every prime $p$, Proposition~\ref{Prop-Sec4-ExpAdicRank} provides a circumference $L_0$ with $c_p(L_0)>0$. A nonzero element of $E_{L_0}[p]$ therefore extends to a compatible family along the cofinal sequence $L_r=L_0r!$.
    Consequently,
    \beqn
    \B'[p] = \varprojlim_LE_L[p] \neq 0.
    \eqnn
\end{proof}

\begin{theorem}[Failure of Opposite Mixed-Limit Commutation]~\label{Th-Sec7-FailOppMixLimiComm}
    The comparison homomorphism
    \beqn
    \Omega: \A' \longrightarrow \B'
    \eqnn
    is injective but not surjective. Moreover,
    \beq
    { \im~\Omega \cap \operatorname{Tor}(\B') = \{0\}.
    }
    \eqn
\end{theorem}
\begin{proof}
    Injectivity follows from Theorem~\ref{Th-Sec7-InjOppCompar}. By Theorem~\ref{Th-Sec5-FixDepthTransInvLim}, each $H_n \cong \widehat{\Z}^{2n}$ is torsion-free. Since the longitudinal embeddings are injective, their direct limit $\A'$ is torsion-free. Hence $\im~\Omega$ contains no nonzero torsion elements. However, Lemma~\ref{Lem-Sec7-TorsionTargetGrp} shows that $\B'$ contains nonzero $p$-torsion for every prime $p$. Therefore $\Omega$ cannot be surjective.
\end{proof}

\begin{proposition}[Explicit Longitudinal-Depth Obstruction]
    For every prime $p$, there exists an element $\beta^{(p)} \in \B'[p] \setminus \operatorname{Im}\Omega$ whose minimum representing longitudinal depth is explicitly determined.
    For $p\neq5$, whenever $d_p\mid L$,
    \beqn
    N_{\min}^{(p)}(L)=p^{v_p(L)}.
    \eqnn
    For $p=5$, whenever $L$ is even,
    \beqn
    N_{\min}^{(5)}(L) = \l\lceil\dfrac{5^{v_5(L)}}2\r\rceil.
    \eqnn
\end{proposition}
\begin{proof}
    Let $e_L$ be the idempotent corresponding to the $q$-primary component of $\F_p[x]/(x^L-1)$. Choose an integral lift $\widetilde{e}_L$, and define $\beta_L = [\widetilde{e}_L/p]\in E_L$.
    Since $e_L$ belongs to the $q$-primary component, some power $q^N$ annihilates it modulo $p$. Consequently, $b^N\widetilde{e}_L\in pR_L$, which shows that $\beta_L$ belongs to $E_L$.
    The folding maps preserve these idempotents, giving a compatible element $\beta^{(p)}\in\B'[p]$.
    By Theorem~\ref{Th-Sec7-ImgOppComp},
    \beqn
    \beta_L\in\operatorname{Im}j_N^L \iff q^N\beta_L=0.
    \eqnn
    The multiplicities of the $q$-primary factors of $x^L-1$, calculated in Proposition 4.2, give the stated minimum depths. These are unbounded as $L$ varies, so $\beta^{(p)}\notin\operatorname{Im}\Omega$.
\end{proof}

\begin{lemma}[New Compatible Lifts]~\label{Lem-Sec7-NewCompatLifts}
    Let $L\mid K$, with $K>L$, and define
    \beqn
    R_{K,L} = \dfrac{D_K}{D_L} > 1,~\qquad~\qquad~ D_L=\det B_L.
    \eqnn
    For every $a\in S(n,L)$, there exists $b\in S(n+1,K)$ such that
    \beq
    {\Psi_{K,L}^{n+1}(b)=J_{n,n+1}^{L}(a),~\qquad~\qquad~ b \notin \operatorname{Im} J_{n,n+1}^{K}.}
    \eqn
\end{lemma}
\begin{proof}
    Consider the fiber
    \beqn
    \FF = (\Psi_{K,L}^{n+1})^{-1} \big(J_{n,n+1}^L(a) \big).
    \eqnn
    Surjectivity of transverse folding gives $|\FF| = R_{K, L}^{n+1}$. By compatibility and injectivity of longitudinal embeddings, exactly $R_{K, L}^n$ elements of this fiber arise from longitudinal depth $n$. Therefore,
    \beq
    { |\FF \setminus \im~J_{n,n+1}^K| = R_{K,L}^n(R_{K,L}-1) > 0. }
    \eqn
    Hence a compatible lift exists outside the previous longitudinal stage.
\end{proof}
The lemma also gives an explicit family outside $\im~\Omega$. Choose $L_r = r!$ and recursively select $\beta_r \in S(r, L_r)$ satisfying
\beqn
\Psi_{L_{r+1},L_r}^{r+1}(\beta_{r+1}) = J_{r,r+1}^{L_r}(\beta_r),
\eqnn
with
\beq
\beta_{r+1} \notin \operatorname{Im}J_{r,r+1}^{L_{r+1}}.
\eqn
Starting with $\beta_1 = 0$, Lemma~\ref{Lem-Sec7-NewCompatLifts} ensures that these choices are possible. Since $\{L_r\}$ is cofinal under divisibility, their images in the longitudinal direct limits define a compatible element $\beta \in B'$. This element cannot be represented at any uniformly bounded longitudinal depth. Indeed, a representation at depth $N$ would, for $r>N$, force
\beqn
\beta_r \in \im~J_{r-1,r}^{L_r},
\eqnn
contrary to its construction. Thus, the counting argument gives a constructive refinement of Theorem~\ref{Th-Sec7-FailOppMixLimiComm}

\subsection{Density of the Opposite Comparison Map}
Equip each $E_L$ with the discrete topology and $\B' = \varprojlim_LE_L$ with the corresponding inverse-limit topology.

\begin{proposition}[Dense Proper Image]~\label{Prop-Sec7-DenseOppComp}
    The canonical comparison homomorphism $\Omega: \A' \longrightarrow \B'$ has dense, proper image. That is
    \beq
    \overline{\Omega(\A')} = \B',~\qquad~\qquad~ \Omega(\A') \neq \B'.
    \eqn
\end{proposition}
\begin{proof}
    Properness follows from Theorem~\ref{Th-Sec7-FailOppMixLimiComm}. Let $\beta = (\beta_L)_L \in \B'$, and fix finitely many circumferences $L_1,\ldots,L_s$. Choose $K = \operatorname{lcm}(L_1, \ldots, L_s)$. Since $E_K = \varinjlim_n S(n,K)$, there exist $N \geq 1$ and $b_K \in S(N, K)$ representing $\beta_K$. \\
    The transverse folding maps are surjective, so the canonical projection $H_N = \varprojlim_L S(N, L) \longrightarrow S(N, K)$ is surjective. It follows from the fact that the inverse system consists of finite groups with surjective bonding maps. Hence, $b_K$ extends to a transverse-compatible family $a \in H_N$, defining an element of $A'$.\\
    By construction,
    \beqn
    \Omega(a)_K = \beta_K,
    \eqnn
    and transverse compatibility gives
    \beqn
    \Omega(a)_{L_i} = \beta_{L_i},~\qquad~\qquad~ 1 \leq i \leq s.
    \eqnn
    Thus, every finite collection of coordinates of an arbitrary element of $\B'$ can be matched by an element of $\Omega(\A')$. Since such conditions form a neighborhood basis for the inverse-limit topology, $\Omega(\A')$ is dense in $\B'$. Together with properness, this completes the proof.
\end{proof}
Consequently, both mixed comparison homomorphisms are injective with dense, proper images. Their failure of surjectivity is therefore an infinite-level phenomenon, arising from the absence of a uniform finite representation in the respective geometric parameter.

\section{Duality and Mixed-Limit Pairing}~\label{Sec-Dual_Gen_Poly}

\subsection{Perfect Pairings on Finite Sandpile Groups}
We first establish a natural duality on the finite sandpile groups. Since $B_L$ is symmetric and nonsingular, define the bilinear pairing
\beq
{\langle \cdot,\cdot \rangle_{n, L}: S(n, L) \times S(n, L) \longrightarrow \Q/\Z,~\qquad~\qquad~ \langle[u],[v]\rangle_{n,L} = u^TB_L^{-n}v~\qquad~\pmod{\Z}.}
\eqn

\begin{proposition}[Perfect Pairing]~\label{Prop-Sec8-PerPair}
    For every $n, L \geq 1$, the pairing $\langle \cdot,\cdot \rangle_{n, L}$ is well-defined, symmetric, bilinear, and nondegenerate. Consequently, it is a perfect pairing on $S(n, L)$.
\end{proposition}
\begin{proof}
    If $u$ is replaced by $u + B_L^n a$, with $a \in \Z^L$, then
    \beqn
    (u+B_L^na)^TB_L^{-n}v - u^TB_L^{-n}v = a^Tv \in \Z.
    \eqnn
    The same argument applies to the second variable, proving well-definedness. Symmetry and bilinearity follow from the symmetry of $B_L^{-n}$. \\
    Now suppose $\langle [u],[v] \rangle_{n, L} = 0$ for every $v \in \Z^L$. Then $u^TB_L^{-n}v \in \Z$ for all such $v$, implying $B_L^{-n}u \in \Z^L$. Hence $u \in B_L^n \Z^L$, so $[u] = 0$ in $S(n, L)$. Thus the pairing is nondegenerate and, since $S(n, L)$ is finite, perfect.
\end{proof}
For $n = 1$, this pairing agrees, up to the convention for the sign of the Laplacian, with the monodromy pairing on the critical group of the wheel graph~\cite{Shokrieh_2010}.

\subsection{Adjointness of the Natural Homomorphisms}
The perfect pairings relate longitudinal projections to embeddings and transverse repetition to folding homomorphisms.
\begin{proposition}[Adjointness of Longitudinal and Transverse Homomorphisms]~\label{Prop-Sec8-AdjLongTransHomo}
    For $m \geq n$ and $L \mid K$, the natural homomorphisms satisfy
    \begin{equation}
        {
        \begin{aligned}
            \l\langle \pi_{m,n}^L(u),v \r\rangle_{n,L} = \l\langle u,J_{n,m}^L(v) \r\rangle_{m,L},\\
            \l\langle \Phi_{L,K}^n(u),v \r\rangle_{n,K} = \l\langle u,\Psi_{K,L}^n(v)\r\rangle_{n,L}.
        \end{aligned}
        }
    \end{equation}
\end{proposition}
\begin{proof}
    For the longitudinal maps,
    \beqn
    \l\langle u,J_{n,m}^L(v) \r\rangle_{m,L} = u^TB_L^{-m}B_L^{m-n}v = u^TB_L^{-n}v =\l\langle \pi_{m,n}^L(u),v\r\rangle_{n, L}~\quad~\text{modulo~} \Z.
    \eqnn
    For the transverse maps, using $F_{K,L} = P_{L,K}^T$ and $F_{K,L}B_K = B_LF_{K,L}$, we obtain
    \beqn
    \l\langle \Phi_{L,K}^n(u),v \r\rangle_{n,K} = (P_{L,K}u)^T B_K^{-n}v = u^T F_{K,L} B_K^{-n} v = u^T B_L^{-n} F_{K,L} v = \l\langle u,\Psi_{K,L}^n(v)\r\rangle_{n, L}~\quad~\text{modulo~} \Z.
    \eqnn
    This establishes both adjointness relations.
\end{proof}

The perfect pairings imply a duality between the kernels and cokernels of the corresponding adjoint homomorphisms. In particular,
\beq
\operatorname{coker}\Phi_{L,K}^n \cong \l(\ker\Psi_{K,L}^n\r)^\vee,
\eqn
where $G^\vee = \operatorname{Hom}(G, \Q/\Z)$ denotes the character group of a finite Abelian group. Consequently,
\beq
\l| \operatorname{coker}\Phi_{L,K}^n \r| = \l|\ker\Psi_{K,L}^n\r| = \l( \dfrac{D_K}{D_L} \r)^n.
\eqn
Similarly, the kernel of a longitudinal projection is dual to the cokernel of the corresponding longitudinal embedding. \\
These dualities extend to the fixed-parameter limiting groups. For fixed $L$, the longitudinal inverse and direct limits are Pontryagin dual
\beq
\widehat{S}_L=\varprojlim_n S(n,L)
\eqn
\beq
{E_L = \varinjlim_n S(n,L) \cong \bigoplus_{p\mid D_L} \l( \Q_p/\Z_p \r)^{c_p(L)}.}
\eqn
Likewise, for fixed $n$, the transverse inverse and direct limits satisfy
\beq
{H_n = \varprojlim_L S(n,L) \cong \widehat{ \Z}^{2n},~\qquad~\qquad~H_n^\vee \cong D_n \cong( \Q/\Z)^{2n}.}
\eqn
These identifications are compatible with the natural homomorphisms and provide the basis for a common pairing between the mixed-limit comparison maps.

\subsection{A common pairing for the mixed-limit comparison maps}
The finite-stage perfect pairings induce a natural bilinear pairing between the source groups of the two mixed-limit comparison homomorphisms. Recalling
\beqr
\A = \varinjlim_L \widehat{S}_L,\qquad~\qquad~ \A' = \varinjlim_n H_n.
\eqnr
Let $a \in \A$ be represented at circumference $L$ by a longitudinally compatible sequence
\beqn
a = (a_n)_{n\geq 1} \in \widehat{S}_L.
\eqnn
Let $a' \in A'$ be represented at longitudinal depth $m$ by a transversely compatible family
\beqn
a' = (a'_K)_K \in H_m.
\eqnn
Define
\beq
{ \la a, a'\ra = \la a_m, a'_L \ra_{m,L}. }~\label{Eq-Sec8-CommPair}
\eqn

\begin{theorem}[Pairing of the mixed-limit groups]
    Equation~\eqref{Eq-Sec8-CommPair} is independent of the chosen representatives and induces a well-defined bilinear map
    \beq
    {\langle \cdot,\cdot \rangle: \A \times \A' \longrightarrow \Q/\Z.}
    \eqn
    This pairing separates points in both variables.
\end{theorem}
\begin{proof}
    We first verify independence of the representatives. If $a$ is represented at a larger circumference $K$, where $L\mid K$, Proposition~\ref{Prop-Sec8-AdjLongTransHomo} gives
    \beqn
    \la \Phi_{L,K}^m(a_m),a'_K \ra_{m,K} = \la a_m,\Psi_{K,L}^m(a'_K)\ra_{m,L} = \la a_m,a'_L \ra_{m,L}.
    \eqnn
    Similarly, replacing the longitudinal depth $m$ by $r\geq m$ gives
    \beqn
    \la a_r,J_{m,r}^L(a'_L) \ra_{r,L} = \la \pi_{r,m}^L(a_r),a'_L\ra_{m,L} = \la a_m,a'_L\ra_{m,L}.
    \eqnn
    Thus the value is unchanged under either enlargement. Since any two representatives admit a common enlargement, the pairing is well-defined and bilinear.
    To prove that it separates points, let $a\neq 0$ in $\A$. Some component $a_m \in S(m, L)$ is nonzero. By the perfectness of the finite pairing, there exists $v\in S(m,L)$ such that
    \beqn
    \la a_m,v \ra_{m,L} \neq 0.
    \eqnn
    Since the transverse folding maps are surjective, $v$ extends to a compatible family $a'\in H_m$. Consequently,
    \beqn
    \la a, a' \ra \neq 0.
    \eqnn
    Conversely, if $a'\neq 0$, some component $a'_L\in S(m, L)$ is nonzero. Perfectness provides $v\in S(m, L)$ pairing nontrivially with $a'_L$. By surjectivity of longitudinal projections, $v$ extends to an element $a \in \widehat{S}_L$, giving
    \beqn
    \la a, a' \ra \neq 0.
    \eqnn
    Hence the pairing separates points in both variables.
\end{proof}
The identifications $D_n \cong H_n^\vee$ and $E_L\cong \widehat{S}_L^\vee$ allow elements of $\B = \varprojlim_n D_n$ and $\B' = \varprojlim_L E_L$ to be evaluated, respectively, on elements of $\A' = \varinjlim_n H_n$ and $\A = \varinjlim_L\widehat{S}_L$.

\begin{corollary}[Adjoint Interpretation of the Comparison Maps]
    The two mixed-limit comparison homomorphisms
    \beqn
    \Theta: \A \longrightarrow \B,~\qquad~\qquad~ \Omega:\A'\longrightarrow \B'
    \eqnn
    are related by the common pairing. More precisely, the compatible finite-stage dualities give
    \beq
    { \Theta(a)(a') = \la a, a'\ra = \Omega(a')(a),}
    \eqn
    where the evaluations are understood through the identifications $D_n\cong H_n^\vee$ and $E_L\cong\widehat{S}_L^\vee$. Here $(\cdot)^\vee$ denotes the continuous character group of a profinite Abelian group.
\end{corollary}
\begin{proof}
    For representatives $a = (a_n)_n \in \widehat{S}_L$ and $a' = (a'_K)_K \in H_m$, both evaluations reduce, by Proposition~\ref{Prop-Sec8-AdjLongTransHomo}, to the finite pairing $\la a_m,a'_L\ra_{m,L}$. Thus they coincide with the pairing in Eq.~\eqref{Eq-Sec8-CommPair}.
\end{proof}
The finite-stage perfect pairings identify $S(n, L)$ with its character group. By Proposition~\ref{Prop-Sec8-AdjLongTransHomo}, these identifications interchange repetition with the dual of folding and longitudinal projections with the dual of embeddings. Passing to the corresponding limits gives the stated continuous-character identifications.

\subsection{Abstract Structure of the Mixed-Limit Cokernels}
\begin{theorem}[Structure of the Mixed-Limit Cokernels]
    The two mixed-limit cokernels are isomorphic as abstract Abelian groups
    \beqn
    \operatorname{coker}\Theta \cong \operatorname{coker}\Omega \cong \Q^{(\mathfrak{c})} \oplus \bigoplus_p (\Q_p/\Z_p)^{(\mathfrak{c})},
    \eqnn
    where $\mathfrak{c}=2^{\aleph_0}$, and the superscript denotes a direct sum of $\mathfrak c$ copies. Moreover, both cokernels have indiscrete quotient topologies.
\end{theorem}
\begin{proof}
    Let $C = \B/\operatorname{Im}\Theta$, and $C'=\B'/\operatorname{Im}\Omega$. By Section~\ref{Subsec-Sec6-StrucTargetGrp}, $\B$ is divisible. The group $\B'$ is also divisible: for every $\beta=(\beta_L)_L\in\B'$ and $m\geq1$, the sets
    \beqn
    X_L=\{\gamma\in E_L:m\gamma=\beta_L\}
    \eqnn
    are nonempty and finite, since $E_L$ is divisible with finite $m$-torsion. Their inverse limit is nonempty and provides an $m$-th root of $\beta$. Consequently, $C$ and $C'$ are divisible Abelian groups~\cite{Fuchs_1970}.
    For every prime $p$, the inverse-limit descriptions of the $p$-primary components give
    \beqn
    |\B[p]|=|\B'[p]|=\mathfrak c.
    \eqnn
    Indeed, these are inverse limits of finite $p$-torsion groups with surjective bonding maps and unbounded dimensions. Since Theorems 6.3 and 7.5 establish
    \beqn
    \operatorname{Im}\Theta\cap\operatorname{Tor}(\B) = \operatorname{Im}\Omega\cap\operatorname{Tor}(\B') =
    \{0\},
    \eqnn
    both $C[p]$ and $C'[p]$ have dimension $\mathfrak{c}$ over $\F_p$. It remains to determine their rational ranks. Choose an almost-disjoint family $\{P_i\}_{i\in I}$ of infinite sets of primes, with $|I|=\mathfrak{c}$. For $C$, construct elements $t_i\in\B$ whose coordinates have order $p$ precisely for primes $p\in P_i$. Every element of $\operatorname{Im}\Theta$ has prime support contained in the finite set of prime divisors of some $D_L$. Therefore, no nonzero finite integral combination of the $t_i$, multiplied by a positive integer, belongs to $\operatorname{Im}\Theta$. Their classes are consequently linearly independent modulo $\operatorname{Tor}(C)$.
    Similarly, using the primary decomposition $\B'=\prod_p\B'_p$, choose nonzero $u_p\in\B'_p[p]$, and let $t_i'$ have $p$-component $u_p$ for $p\in P_i$ and zero otherwise. If a nonzero multiple of a finite integral combination belonged to $\operatorname{Im}\Omega=\bigcup_N\B'[q^N]$, then a nonzero $p$-torsion component would be annihilated by $q^N$, contradicting Theorem~\ref{Th-Sec7-FailOppMixLimiComm}. Thus these classes are also linearly independent modulo torsion.  For the first target group, $\B[p] \cong \varprojlim_n \F_p[x]/(q(x)^n)$. For the second target, the proof of Lemma~\ref{Lem-Sec7-TorsionTargetGrp} identifies $\B'[p]$ with the inverse limit of the corresponding $q$-primary components under transverse folding.
    Since both cokernels have cardinality at most $\mathfrak{c}$, their rational ranks equal $\mathfrak{c}$. The classification of divisible Abelian groups now completes the proof of the theorem.

    Finally, Theorem~\ref{Th-Sec6-DensePropImg} and Proposition~\ref{Prop-Sec7-DenseOppComp} establish that both comparison images are dense. Their quotient topologies are therefore indiscrete.
\end{proof}

\section{Directed Cylinders over Cyclic Graph Covers}~\label{Sec-CyclicGraphCovers}
The preceding constructions extend naturally to directed cylinders with more general transverse graphs. We first establish the longitudinal reduction for an arbitrary finite graph and then consider cyclic graph coverings, for which the polynomial-module framework and transverse limits remain applicable. An explicit sunlet example illustrates a new arithmetic phenomenon.

\subsection{General Transverse Graphs and Longitudinal Reduction}
Let $G=(V, E)$ be a finite connected undirected multigraph with $r=\mid V\mid $ and Laplacian $\Delta_G$. For $n\geq 1$, we construct a directed cylinder of depth $n$ by taking $n$ copies of $G$ with an additional outgoing edge from each vertex to its counterpart in the next layer, or to the sink at the final layer. The transverse toppling operator is
\beqn
B_G = I_r + \Delta_G.
\eqnn
Since $\Delta_G$ is symmetric and positive semi-definite, $B_G$ is symmetric, positive definite, and nonsingular.

\begin{proposition}[Longitudinal Reduction]~\label{Prop-Sec-9-LongReduc}
    For every $n \geq 1$,
    \beq
    {S(n, G) \cong {\Z^r}/{B^n_G\Z^r},~\qquad~\qquad~\qquad~ \mid S(n, G) \mid = \det(I_r + \Delta_G)^n.}
    \eqn
\end{proposition}
\begin{proof}
    The reduced toppling matrix has the same block-bidiagonal form as~\eqref{Eq-Sec2-Delta-nL}, with $B_L$ replaced by $B_G$. Consequently, the longitudinal elimination argument of Section~\ref{SubSec-Sec2-Def} applies without modification, giving the stated isomorphism and cardinality.
\end{proof}
For $G = C_L$, we recover $B_G = 3I - T_L - T_L^{-1}$. Moreover, the longitudinal projections and embeddings extend directly, as does Theorem~\ref{Th-Sec4-LongCompletion}, with the $p$-adic ranks determined by the generalized zero-eigenspaces of $B_G \bmod p$. For $n= 1$, $B_G$ is the reduced Laplacian of the cone over $G$, connecting this construction with the critical groups of graph cones~\cite{Alfaro_2012}.

\subsection{Cyclic Coverings and Transverse Limits}
Let $G$ be a finite undirected graph equipped with an integer voltage assignment $\alpha$. For each $L\geq1$, its cyclic covering $G_L$ has vertex set $V(G)\times\Z/L\Z$, where an edge $u\to v$ of voltage $a$ lifts to an edge from $(u,j)$ to $(v,j+a)$. Whenever $L\mid K$, reduction modulo $L$ defines a covering $G_K\to G_L$~\cite{Kwon_2021}. Let $\Lambda=\Z[x,x^{-1}]$, and define the twisted transverse operator and associated module by
\beq
{A_\alpha(x) = I_r+\Delta_\alpha(x),~\qquad~\qquad~N_n = \coker_\Lambda A_\alpha(x)^n.}
\eqn
Here $\Delta_\alpha(x)$ is the voltage-weighted Laplacian, with edge contributions involving $x^{\alpha(e)}$ and $x^{-\alpha(e)}$. The original directed cylinder corresponds to $A_\alpha(x) = 3-x-x^{-1}$. For an oriented edge $e:u\to v$ with voltage $a$, the twisted adjacency matrix has contributions $x^a$ in position $(u,v)$ and $x^{-a}$ in position $(v,u)$. A loop of voltage $a$ contributes $x^a+x^{-a}$ to the corresponding diagonal entry. The twisted Laplacian is the degree matrix minus this weighted adjacency matrix, with loops counted twice in the vertex degree.

\begin{theorem}[Polynomial Presentation for Cyclic Coverings]
    For every $n, L \geq 1$,
    \beq
    { S(n,G_L) \cong N_n \otimes_\Lambda\Lambda/(x^L-1) \cong N_n/(x^L-1)N_n. }
    \eqn
    For $L\mid K$, transverse repetition is induced by multiplication by$h_{L,K}(x) = \frac{x^K-1}{x^L-1}$,
    while folding is induced by the natural quotient.
\end{theorem}
\begin{proof}
    Imposing $x^L = 1$ on $A_\alpha(x)$ gives the transverse operator $I + \Delta_{G_L}$. Proposition~\ref{Prop-Sec-9-LongReduc} and the right exactness of tensor products yield the stated presentation. The repetition and folding maps follow from the factorization $x^K-1=(x^L-1)h_{L, K}(x)$.
\end{proof}

\begin{theorem}[Fixed-Depth Transverse Limits]~\label{Th-Sec9-FixDepTransLim}
    Suppose that $f_\alpha(x) = \det A_\alpha(x)$ is primitive, meaning that its coefficients have greatest common divisor one. Then transverse repetition is injective, and for every fixed $n\geq1$,
    \beq
    {
    \varinjlim_L S(n,G_L) \cong (N_n\otimes_{\Z}\Q)/N_n,~\qquad~\qquad~\quad~ \varprojlim_L S(n,G_L) \cong \widehat{N}_n.}
    \eqn~\label{Th-Sec9-FixDepthTransLim}
\end{theorem}
\begin{proof}
    For $|z|=1$, the twisted Laplacian $\Delta_\alpha(z)$ is positive semi-definite, so $A_\alpha(z)$ is positive definite. Hence $f_\alpha$ has no roots of unity. Primitivity implies that $N_n$ is torsion-free: reduction of its presentation modulo any prime $p$ remains injective, since $f_\alpha\bmod p\neq0$. Moreover, $N_n/mN_n$ is finite for every $m\geq1$, because $N_n$ is annihilated by $f_\alpha^n$, whose reduction is nonzero modulo every prime. Let $L$ such that $(x^L-1)M_n \subseteq mM_n$. Then there exists $w \in N_n$ satisfying $(x^L-1)v = mw$. Since $N_n$ is torsion-free and $x^L-1$ is invertible on $N_n \otimes \Q$, $\dfrac{v}{m} = \dfrac{w}{x^L-1}$. Therefore, every element of $(N_n \otimes \Q)/N_n$ comes from a finite circumference.
    Writing $V_n=N_n\otimes\Q$, multiplication by $x^L-1$ is invertible on $V_n$. Thus the maps $[v]\longmapsto[(x^L-1)^{-1}v]$ embed $S(n,G_L)$ into $V_n/N_n$, compatibly with repetition. Since multiplication by $x$ has finite order on each finite quotient $N_n/mN_n$, every element of $V_n/N_n$ occurs at some circumference. This proves the direct-limit formula and injectivity of repetition.
    The same finite-order argument shows that the subgroups $(x^L-1)N_n$ are cofinal with $mN_n$, giving the profinite completion in the inverse-limit formula.
\end{proof}
Unlike the original cycle, $N_n$ need not be a free Abelian group of finite rank. Therefore, the resulting transverse limits can exhibit different prime-primary structures.

\begin{proposition}[Prime-Primary Ranks of Transverse Limits]~\label{Prop-Sec9-PrimePrimaryRanks}
    Let $f_\alpha(x)=\det A_\alpha(x)$ be primitive. For each prime $p$, let $s_p$ denote the difference between the largest and smallest exponents appearing with nonzero coefficients in $f_\alpha(x)\bmod p$. Then, for every $n \geq 1$,
    \beqn
    \begin{aligned}
    \varinjlim_L S(n, G_L) \cong \bigoplus_p(\Q_p/\Z_p)^{ns_p},~\qquad~\qquad~\varprojlim_L S(n, G_L) \cong \prod_p\Z_p^{ns_p}.
    \end{aligned}
    \eqnn
\end{proposition}
\begin{proof}
    By Theorem~\ref{Th-Sec9-FixDepTransLim}, the transverse limits are determined by $N_n$. Since $\F_p[x, x^{-1}]$ is a principal ideal domain, Smith normal form applied to $A_\alpha(x)^n~\mod{p}$ gives
    \beqn
    \dim_{\F_p} \l( N_n/pN_n \r) = ns_p.
    \eqnn
    The module $N_n$ is torsion-free, and its quotients $N_n/p^kN_n$ are finite and free of rank $ns_p$ over $\Z/p^k\Z$. Consequently, the corresponding $p$-primary parts of the rational quotient and profinite completion are $(\Q_p/\mathbb Z_p)^{ns_p}$ and $\Z_p^{ns_p}$, respectively. Taking the direct sum and product over all primes proves the result.
\end{proof}
\subsection{The Sunlet Graph}
Consider the base graph with two vertices $u,v$, a loop of voltage one at $u$, and an edge of voltage zero connecting $u$ and $v$. Its $L$-fold cyclic covering $G_L$ is the sunlet graph, consisting of a cycle with one pendant vertex at each cycle vertex. The corresponding twisted operator is
\beq
{ A_\alpha(x)=
    \begin{pmatrix}
        4-x-x^{-1}&-1\\
        -1&2
    \end{pmatrix},
}
\eqn
with determinant
\beq
{ f_\alpha(x) = 7-2x-2x^{-1} = -x^{-1}(2x^2-7x+2).}
\eqn
Although $f_\alpha$ is primitive, the associated quadratic polynomial is not monic over $\Z$. This produces a different arithmetic structure.

\begin{proposition}[Transverse Limits of the Sunlet Family]~\label{Prop-Sec9-SunletLimits}
    For every $n \geq 1$,
    \beq
    {
    \varinjlim_L S(n,G_L) \cong \bigoplus_{p\neq2}(\Q_p/\Z_p)^{2n},~\qquad~\qquad~\qquad~ \varprojlim_L S(n,G_L) \cong \prod_{p\neq2}\Z_p^{2n}.
    }
    \eqn
    In particular, the $2$-primary components vanish.
\end{proposition}
\begin{proof}
    The twisted determinant of the sunlet graph is $f_\alpha(x)=7-2x-2x^{-1}$. Reducing modulo $2$, we obtain $f_\alpha(x)\equiv 1\pmod2$, whereas for every odd prime $p$, the reduction retains both nonzero extreme coefficients. Consequently,
    \beqn
    s_p =
        \begin{cases}
        0,&p=2,\\
        2,&p\neq2.
        \end{cases}
    \eqnn
    The result follows immediately from Proposition~\ref{Prop-Sec9-PrimePrimaryRanks}, which gives the $p$-primary ranks of the transverse limits. In particular, every finite sandpile group $S(n, G_L)$ has odd order because the transverse toppling matrix is invertible modulo $2$.
\end{proof}
For example, at $L=4$, evaluating $f_\alpha$ at the fourth roots of unity gives
$\det(I+\Delta_{G_4}) = 3\cdot7\cdot11\cdot7 = 1617$, and hence $|S(n,G_4)|=1617^n$. The sunlet example shows that, unlike the monic quadratic case of the original cylinder, the arithmetic structure of transverse limits can depend on the coefficients of the twisted determinant. In particular, certain prime-primary components may disappear entirely. The corresponding mixed-limit comparisons for general covering families require additional analysis and are left for future investigation.

\section{Discussion and Conclusion}~\label{Sec-Concl}
In this work, we have investigated the algebraic limiting structures of directed Abelian sandpile groups on finite cylindrical lattices with longitudinal depth $n$ and transverse circumference $L$. Building on the finite-group representation established in our earlier work~\cite{Quadir_arXiv2026}, we developed a polynomial-module framework and constructed compatible longitudinal projections and embeddings, together with transverse repetition and folding homomorphisms. We obtained explicit descriptions of the associated direct and inverse limits, including the $p$-adic structure of longitudinal completions and the interpretation of transverse limits through periodic points of toral automorphisms. The finite-level $p$-rank formulas further connect the arithmetic structure of finite sandpile groups with their limiting behavior.

Our principal results concern the interchange of longitudinal and transverse limiting procedures. We established that the same-direction iterated limits commute canonically, whereas both mixed comparison homomorphisms are injective but not surjective, with dense and proper images. These images are characterized intrinsically by a uniform finite transverse period and a uniformly bounded longitudinal depth, respectively. The failure of surjectivity admits a common structural explanation through torsion, while explicit arithmetic constructions provide quantitative refinements of these obstructions. In particular, we determined prime-dependent minimum transverse periods and constructed compatible torsion elements whose minimum representing longitudinal depths grow without bound as the circumference increases.

We further established perfect pairings on finite sandpile groups, under which longitudinal projections are adjoint to embeddings and transverse repetition is adjoint to folding. These adjointness relations induce a common bilinear pairing between the sources of the two mixed comparisons. Moreover, we determined the structures of their cokernels, showing that they are isomorphic as abstract divisible Abelian groups, although no canonical isomorphism that preserves their additional module structures is established. Both cokernels carry indiscrete quotient topologies. We also extended the fixed-depth transverse limit constructions to directed cylinders over general transverse graphs and their cyclic coverings. Under a primitivity condition on the twisted determinant, the prime-primary ranks of these limits are determined by their reductions over finite fields. The sunlet example illustrates this arithmetic dependence through the disappearance of the $2$-primary component.

Several mathematical questions remain open. Although the abstract structures of the mixed-limit cokernels have been determined, their finer module-theoretic properties and possible canonical relationships remain to be investigated. Another natural direction is to extend the mixed-limit comparisons to general cyclic graph coverings, including the characterization of their images and arithmetic obstructions. Further problems concern the Smith normal forms of higher powers of transverse operators, multidimensional covering towers, and connections between algebraic limiting structures and sandpile dynamics. Finally, we emphasize that the present results concern algebraic limits under explicitly defined homomorphisms and do not directly imply corresponding statements about infinite-volume limits, avalanche statistics, or stochastic dynamical observables.

{
  \def\addcontentsline#1#2#3{}
  \section*{Acknowledgment}
}
AQ gratefully acknowledges Nikita Kalinin and Mikhail Shkolnikov for their valuable discussions, guidance, careful reviews, and insightful suggestions throughout the development of this manuscript. AQ is particularly grateful to Mikhail Shkolnikov for providing detailed mathematical observations, proofs, and extensions that substantially improved its exposition and results. AQ used ChatGPT 5.6 Luna (OpenAI) for language editing. The author takes full responsibility for the accuracy and originality of the manuscript.

\bibliographystyle{oup-citation-order}
\bibliography{p6references}

@article{Dhar_1989,
	title = {Exactly solved model of self-organized critical phenomena},
	volume = {63},
	issn = {00319007},
	url = {https://link.aps.org/doi/10.1103/PhysRevLett.63.1659},
	doi = {10.1103/PhysRevLett.63.1659},
	journal = {Physical Review Letters},
	author = {Dhar, D. and Ramaswamy, R.},
	year = {1989},
	pages = {1659--1662},
}

@article{Bak_1987,
	title = {Self-organized criticality: {An} explanation of the 1/f noise},
	volume = {59},
	issn = {00319007},
	url = {https://link.aps.org/doi/10.1103/PhysRevLett.59.381},
	doi = {10.1103/PhysRevLett.59.381},
	journal = {Physical Review Letters },
	author = {Bak, P. and Tang, C. and Wiesenfeld, K.},
	year = {1987},
	pages = {381--384},
}

@article{Dhar_1995,
	title = {Algebraic aspects of {Abelian} sandpile models},
	volume = {28},
	issn = {0305-4470, 1361-6447},
	url = {https://iopscience.iop.org/article/10.1088/0305-4470/28/4/009},
	doi = {10.1088/0305-4470/28/4/009},
	urldate = {2026-09-09},
	journal = {Journal of Physics A: Mathematics \& General},
	author = {Dhar, D. and Ruelle, P. and Sen, S. and Verma, D. -N.},
	year = {1995},
	pages = {805--831},
}

@article{Lang_2022,
	title = {Sandpile monomorphisms and limits},
	volume = {360},
	issn = {1631-073X, 1778-3569},
	url = {https://comptes-rendus.academie-sciences.fr/mathematique/articles/10.5802/crmath.291/},
	doi = {10.5802/crmath.291},
	journal = {Comptes Rendus. Mathématique},
	author = {Lang, M. and Shkolnikov, M.},
	year = {2022},
	pages = {333--341},
}

@misc{Quadir_arXiv2026,
	title = {The {Directed} {Abelian} {Sandpile} {Model} on {Cylinders}},
	url = {http://arxiv.org/abs/2605.15914},
	doi = {10.48550/arXiv.2605.15914},
	publisher = {arXiv},
	author = {Quadir, A. and Kalinin, N. and Ramaswamy, R.},
	year = {2026},
	note = {arXiv:2605.15914},
}

@article{Biggs_1999,
	title = {Chip-Firing and the Critical Group of a Graph},
	volume = {9},
	issn = {1572-9192},
	url = {https://doi.org/10.1023/A:1018611014097},
	doi = {10.1023/A:1018611014097},
	pages = {25--45},
	journal = {Journal of Algebraic Combinatorics},
	author = {Biggs, N. L.},
	date = {1999-01-01},
	year = {1999},
}

@article{Shkolnikov_2025,
	title = {Algebraic Limits of Sandpiles},
	volume = {2025},
	issn = {1073-7928},
	url = {https://doi.org/10.1093/imrn/rnaf287},
	doi = {10.1093/imrn/rnaf287},
	pages = {rnaf287},
	number = {18},
	journal = {International Mathematics Research Notices},
	author = {Shkolnikov, M.},
	date = {2025-09},
}

@article{Dhar_1990,
	title = {Self-organized critical state of sandpile automaton models},
	volume = {64},
	issn = {00319007},
	url = {https://link.aps.org/doi/10.1103/PhysRevLett.64.1613},
	doi = {10.1103/PhysRevLett.64.1613},
	pages = {1613--1616},
	number = {14},
	journal = {Physical Review Letters},
	publisher = {American Physical Society},
	author = {Dhar, D.},
	year = {1990},
}

@article{Dhar_1999,
	title = {The Abelian sandpile and related models},
	volume = {263},
	issn = {03784371},
	url = {https://doi.org/10.1016/S0378-4371(98)00493-2},
	doi = {10.1016/S0378-4371(98)00493-2},
	pages = {4--25},
	number = {1},
	journal = {Physica A: Statistical Mechanics and its Applications},
	author = {Dhar, D.},
	year = {1999},
}

@article{Dhar_2016,
  title = {Directed Abelian sandpile with multiple downward neighbors},
  author = {Dhar, D. and Pruessner, G. and Expert, P. and Christensen, K. and Zachariou, N.},
  journal = {Phys. Rev. E},
  volume = {93},
  issue = {4},
  pages = {042107},
  numpages = {7},
  year = {2016},
  month = {Apr},
  publisher = {American Physical Society},
  doi = {10.1103/PhysRevE.93.042107},
  url = {https://link.aps.org/doi/10.1103/PhysRevE.93.042107}
}

@article{Kalinin_2016,
	title = {Tropical curves in sandpiles},
	volume = {354},
	issn = {1631-073X, 1778-3569},
	url = {https://comptes-rendus.academie-sciences.fr/mathematique/articles/10.1016/j.crma.2015.11.003/},
	doi = {10.1016/j.crma.2015.11.003},
    pages = {125--130},
	number = {2},
	journal = {Comptes Rendus. Mathématique},
	author = {Kalinin, N. and Shkolnikov, M.},
	urldate = {2026-11-03},
	year = {2016},
	langid = {english},
}

@article{Kalinin_2020,
	title = {Sandpile Solitons via Smoothing of Superharmonic Functions},
	volume = {378},
	issn = {1432-0916},
	url = {https://doi.org/10.1007/s00220-020-03828-8},
	doi = {10.1007/s00220-020-03828-8},
    pages = {1649--1675},
	number = {3},
	journal = {Communications in Mathematical Physics},
	author = {Kalinin, N. and Shkolnikov, M.},
	year = {2020},
}

@article{Lang_2019,
    author = {Lang, M. and Shkolnikov, M.},
    title = {Harmonic dynamics of the abelian sandpile},
    journal = {Proceedings of the National Academy of Sciences},
    volume = {116},
    number = {8},
    pages = {2821-2830},
    year = {2019},
    doi = {10.1073/pnas.1812015116},
    URL = {https://www.pnas.org/doi/abs/10.1073/pnas.1812015116},
    eprint = {https://www.pnas.org/doi/pdf/10.1073/pnas.1812015116},
}

@article{Schmidt_2009,
	title = {Abelian Sandpiles and the Harmonic Model},
	volume = {292},
	issn = {1432-0916},
	url = {https://doi.org/10.1007/s00220-009-0884-3},
	doi = {10.1007/s00220-009-0884-3},
	pages = {721--759},
	number = {3},
	journal = {Communications in Mathematical Physics},
	author = {Schmidt, K. and V., Evgeny},
	date = {2009-12-01},
}

@book{Schmidt_1995,
    address = {Basel},
    author = {Schmidt, K.},
    booktitle = {Dynamical Systems of Algebraic Origin},
    doi = {10.1007/978-3-0348-0277-2},
    isbn = {978-3-0348-0276-5},
    publisher = {Springer Basel},
    title = {{Dynamical Systems of Algebraic Origin}},
    url = {https://link.springer.com/10.1007/978-3-0348-0277-2},
    year = {1995}
}

@article{Dyson_1992,
    author = {Dyson, Freeman J. and Falk, H.},
    doi = {10.1080/00029890.1992.11995900},
    issn = {0002-9890},
    journal = {The American Mathematical Monthly},
    month = {aug},
    number = {7},
    pages = {603--614},
    title = {{Period of a Discrete Cat Mapping}},
    url = {https://www.tandfonline.com/doi/full/10.1080/00029890.1992.11995900},
    volume = {99},
    year = {1992}
}

@book{Lidl_1997,
    author = {Lidl, R. and Niederreiter, H.},
    booktitle = {Finite Fields},
    doi = {10.1017/cbo9780511525926},
    isbn = {9780521392310},
    month = {oct},
    publisher = {Cambridge University Press},
    title = {{Finite Fields}},
    url = {https://www.cambridge.org/core/product/identifier/9780511525926/type/book},
    year = {1996}
}

@article{Shokrieh_2010,
    author = {Shokrieh, F.},
    doi = {10.1515/JMC.2010.002},
    issn = {18622976},
    journal = {Journal of Mathematical Cryptology},
    month = {jul},
    number = {1},
    pages = {43--56},
    title = {{The monodromy pairing and discrete logarithm on the Jacobian of finite graphs}},
    url = {https://www.degruyterbrill.com/document/doi/10.1515/jmc.2010.002/html},
    volume = {4},
    year = {2010}
}

@article{Reiner_2014,
    author = {Reiner, V. and Tseng, D.},
    doi = {10.1016/j.disc.2013.11.008},
    issn = {0012365X},
    journal = {Discrete Mathematics},
    number = {1},
    pages = {10--40},
    title = {{Critical groups of covering, voltage and signed graphs}},
    volume = {318},
    year = {2014}
}

@article{Alfaro_2012,
	title = {On the sandpile group of the cone of a graph},
	volume = {436},
	rights = {https://www.elsevier.com/tdm/userlicense/1.0/},
	issn = {00243795},
	url = {https://linkinghub.elsevier.com/retrieve/pii/S002437951100543X},
	doi = {10.1016/j.laa.2011.07.030},
	pages = {1154--1176},
	number = {5},
	journal = {Linear Algebra and its Applications},
	author = {Alfaro, Carlos A. and Valencia, Carlos E.},
	urldate = {2026-12-08},
	date = {2012-03},
}

@article{Kwon_2021,
	title = {Complexity of the circulant foliation over a graph},
	volume = {53},
	issn = {0925-9899, 1572-9192},
	url = {https://link.springer.com/10.1007/s10801-019-00921-7},
	doi = {10.1007/s10801-019-00921-7},
	pages = {115--129},
	number = {1},
	journal = {J Algebr Comb},
	author = {Kwon, Y. S. and Mednykh, A. D. and Mednykh, I. A.},
	urldate = {2026-12-08},
	date = {2021-02},
}

@article{Eckmann_2023,
	title = {Abelian sandpiles on cylinders},
	volume = {56},
	issn = {1751-8113, 1751-8121},
	url = {https://iopscience.iop.org/article/10.1088/1751-8121/acc435},
	doi = {10.1088/1751-8121/acc435},
	pages = {175001},
	number = {17},
	journal = {J. Phys. A: Math. Theor.},
	author = {Eckmann, J.-P. and Nagnibeda, T. and Perriard, A.},
	urldate = {2026-12-24},
	date = {2023-04-28},
}

@article{Gonet_2022,
     author = {Gonet, Sophia R.},
     title = {Iwasawa {Theory} of {Jacobians} of {Graphs}},
     journal = {Algebraic Combinatorics},
     pages = {827--848},
     year = {2022},
     publisher = {The Combinatorics Consortium},
     volume = {5},
     number = {5},
     doi = {10.5802/alco.225},
     language = {en},
     url = {https://alco.centre-mersenne.org/articles/10.5802/alco.225/}
}

@book{Fuchs_1970,
	location = {New York},
	title = {Infinite Abelian groups},
	isbn = {978-0-12-269601-5 978-0-12-269602-2},
	series = {Pure and applied mathematics; a series of monographs and textbooks},
	pagetotal = {2},
	number = {v. 36},
	publisher = {Academic Press},
	author = {Fuchs, L.},
	date = {1970},
}

\end{document}